\pdfoutput=1
\documentclass[preprints,article,accept,moreauthors]{Definitions/mdpi} 

\usepackage{longtable} 

\firstpage{1} 
\MSidnumber{12120404}
\doinum{10.3390/universe12120404}
\pubvolume{12}
\articlenumber{404}
\pubyear{2026}
\copyrightyear{2026}
\externaleditor{Jie Feng}
\datereceived{30 November 2026}
\datedecision{}
\dateaccepted{16 December 2026}
\datepublished{19 December 2026}

\Title{Ground-Level Signatures of Gamma- and Proton-Induced Extensive Air Showers in the PeV Range $^{\dagger}$
}

\Author{Luis Recabarren Vergara
 $^{1,2,3,}$%
*%
$^{,\ddagger}$%
\orcidA{}%
,
Michele Doro $^{1,2,}$*$^{,\ddagger}$\orcidB{},
Cornelia Arcaro $^2$, 
Tommaso Dorigo $^{2,4,5}$, 
Tommaso Guercio $^1$, 
Riccardo Lui $^1$ and Marinella Visentini $^1$}

\AuthorNames{Luis Recabarren Vergara, Michele Doro, Cornelia Arcaro, Tommaso Dorigo, Tommaso Guercio, Riccardo Lui and Marinella Visentini}

\address{%
$^{1}$ \quad Department
 of Physics and Astronomy, University of Padova, via Marzolo 8, 35131 Padova%
, Italy; tommasoguercio98@gmail.com (T.G.); riccardo.lui@studenti.unipd.it (R.L.); \mbox{visentini.marinella@gmail.com (M.V.)}
\\
$^{2}$ \quad Sezione di Padova, Istituto Nazionale di Fisica Nucleare (INFN)%
, via Marzolo 8, 35131 Padova, Italy; cornelia.arcaro@pd.infn.it (C.A.); tommaso.dorigo@infn.it (T.D.)\\
$^{3}$ \quad Centro di Ateneo di Studi e Attivit\`a Spaziali ``Giuseppe Colombo'' (CISAS), University of Padova, via Venezia 1, 35131 Padova, Italy\\
$^{4}$ \quad Department of Computer Science, Electrical and Space Engineering, Lule\aa ~University of Technology,
 971 87 Lule\aa, Sweden\\
$^{5}$ \quad Universal Scientific Education and Research Network, Italy
}
\corres{Correspondence: luismatias.recabarrenvergara@studenti.unipd.it (L.R.V.); michele.doro@unipd.it (M.D.)}

\firstnote{This paper is an extended version of a part of our conference report: A.~Chiavassa~et~al., Proceedings of Science ICRC2023
 (2023) 273, \url{https://doi.org/10.22323/1.444.0273}.}
\secondnote{These authors contributed equally to this work.}

\abstract{The features that extensive air showers (EAS) imprint on the ground encode the nature of the primary particle and underpin its reconstruction by wide-field, ground-based particle detector arrays. We present a systematic characterization of these ground-level signatures for gamma- and proton-induced showers in the PeV range, through Monte Carlo simulations performed with \texttt{CORSIKA}
 v7.4100, for fixed primary energies from $70~\mathrm{TeV}$ to $7~\mathrm{PeV}$ and zenith angles of $15^{\circ}$ and $35^{\circ}$ at a high-altitude ($4770~\mathrm{m}$ a.s.l.) SWGO-like site. We study the energy and lateral distributions of muons, electrons and photons at the ground, the footprint morphology and its evolution with zenith angle, and the muon lateral containment. While the electromagnetic component is comparable for the two primaries, proton showers contain about one order of magnitude more muons than gamma showers of the same energy. As a direct application, we show that the ratio of the muon density to the electromagnetic particle density provides a clean gamma/hadron discriminator across the two decades in primary energy and at both zenith angles, and that this separation is retained under a realistic $5\%$ sampling of the shower footprint, representative of the sparse outer region of water-Cherenkov detector arrays. We further show that the energetic muons are not produced independently of one another: their per-shower multiplicity is overdispersed with respect to a Poisson distribution of the same mean, and the height of the first interaction accounts for about half of this excess variance in proton showers but for none of it in gamma showers, whose energetic muons instead arrive in bunches from a single rare photonuclear interaction. We finally discuss the residual overlap between muon-rich gamma and muon-poor proton showers and its implications for hadronic interaction models in the context of the Muon Puzzle.}


\begin{document}

\section{Introduction}
High-energy gamma-ray astronomy ranging from $\sim$100~$\mathrm{GeV}$ to $\sim$1~$\mathrm{PeV}$ has transformed our view of non-thermal phenomena in the Milky Way and beyond~\citep{doro2022gammaRaySpecialIssue}. While space-based surveys have mapped the sky up to hundreds of GeV, ground-based facilities have extended sensitivity through the very-high-energy (VHE; $E \gtrsim 100~\mathrm{GeV}$) and ultra-high-energy (UHE; $E \gtrsim 100~\mathrm{TeV}$) regimes. Over~the last decade, observations have revealed Galactic sources capable of accelerating particles to PeV energies (“PeVatrons”), including evidence of PeV protons in the Galactic Center region and detections of photons up to and beyond the PeV scale from multiple Galactic sources~\citep{HESS_GC_PeVatron_2016,LHAASO_12sources_PeV_2021}. These discoveries directly impact the long-standing question of the origin of Galactic cosmic rays (CRs).

Ground-based observatories are particularly important in the VHE-UHE regime, where satellite instruments lack sufficient collection area. On~Earth, these instruments infer primary gamma rays via the extensive air showers
 (EAS) they initiate in the atmosphere. Two complementary techniques are employed. Imaging atmospheric Cherenkov telescopes (IACTs) record the short-lived Cherenkov flashes from the EAS electromagnetic (EM) component, delivering excellent instantaneous sensitivity and angular resolution. Wide field-of-view particle-sampling arrays (notably water-Cherenkov arrays) register the EAS front at the ground. Their large instrumented area and near-continuous duty cycle give access to the rare, highest-energy showers, extending sensitivity to higher energies than IACTs, up~to the PeV scale. Realistic modeling of shower development and detector response is essential for reconstruction, background rejection and performance forecasts. For~this purpose, the~community-standard Monte Carlo (MC) framework \texttt{CORSIKA}~\citep{CORSIKA_Heck_FZKA6019} is~used.

Instruments in this class have progressively opened the VHE--UHE sky from the ground. The~water-Cherenkov detector Milagro~\citep{Milagro}, the~resistive-plate-chamber carpet ARGO-YBJ~\citep{ARGOYBJ} and the Tibet AS$\gamma$ scintillator array~\citep{TibetCrab1999} pioneered continuous, wide-field monitoring at TeV energies. Complemented by an underground water-Cherenkov muon detector array, Tibet AS$\gamma$ selected gamma-ray candidates as muon-poor air showers~\citep{TibetASg2019,TibetASgDiffuse2021}. Their higher-altitude successors, the~High-Altitude Water-Cherenkov observatory (HAWC)~\citep{Abeysekara2017} and the Large High-Altitude Air Shower Observatory (LHAASO)~\citep{lhaasocatalog}, have started PeV gamma-ray astronomy. The~planned Southern Wide-field Gamma-ray Observatory (SWGO)~\citep{SWGOsciencecase} will extend this capability to the southern hemisphere, from~which the Galactic Center area is best~observed.

The all-particle CR energy spectrum exhibits a pronounced steepening, a~``knee'', near~$E_{\rm knee} \sim 3$--$4~\mathrm{PeV}$ (see~\citep{Bister:2025tse} for a recent review). This feature is widely interpreted as a sign that Galactic accelerators reach their maximal rigidity around the PeV scale, so that protons cut off first, near~the knee, followed by~heavier nuclei at $Z$-times higher energies; alternatively, the~knee may reflect a change in Galactic CR transport~\citep{GaisserKneeReview2013}. In~either case, the~knee marks the maximum energy of Galactic protons. Hadronic gamma rays provide a direct tracer of CRs at their acceleration sites: if protons (or nuclei) are accelerated up to energies $E_p \!\gtrsim\! \mathrm{few}\,\mathrm{PeV}$ and inelastically collide with ambient gas, the~ensuing $\pi^0$-decay photons can reach hundreds of TeV to PeV energies ($E_\gamma \sim 0.1\,E_p$ in broad terms). Thus, detection of gamma rays well into the PeV band is compelling evidence for {in situ} hadronic acceleration to the knee. Recent measurements have strengthened this link. For~example, deep observations of the Galactic Center with the High Energy Stereoscopic System (H.E.S.S.) (\url{https://hess-experiment.eu/},
  accessed on 18 December 2026
) reveal a CR population extending to at least $\sim$PeV, consistent with a central accelerator injecting hard-spectrum protons into the surrounding molecular gas~\citep{HESS_GC_PeVatron_2016}. The~LHAASO (\url{http://english.ihep.cas.cn/lhaaso/}, accessed on 18 December 2026) array has detected photons up to $\approx$1.4~PeV, and~its first source catalog now lists 43 sources with emissions above 100 TeV~\citep{lhaasocatalog}, of~which only a handful (Galactic Center, Cygnus Cocoon, G106.3+2.7, W51, V4641 Sgr) are considered genuine PeVatron candidates with hard, uncutoff spectra reaching towards the PeV band. These results imply that multiple Galactic environments can accelerate and confine hadrons to knee-like energies. Gamma-ray astronomy at PeV energies is, therefore, the most direct route to identifying the sources of Galactic CRs up to the knee. It requires both very large collection areas and an efficient rejection of the CR background, which exceeds the gamma-ray flux by several orders of magnitude, and~therefore a detailed understanding of how gamma and proton showers differ at the~ground.

In this work, we investigate the ground-level properties of gamma-ray- and proton-initiated EAS in the energy range 0.07--7~PeV, the~band of the Galactic PeVatron gamma rays and of the cosmic-ray knee discussed above, considering both vertical and inclined events. We place the ground at an altitude of $4770~\mathrm{m\,a.s.l.}$, representative of the high-altitude Andean sites considered for the future SWGO. At~this altitude, the vertical atmospheric depth ($\sim$590~$\mathrm{g\,cm^{-2}}$) is close to the depth of the shower maximum in the energy range considered here, so that more particles reach the ground with~smaller fluctuations than~at lower altitudes. This lowers the energy threshold and improves the sensitivity above $100~\mathrm{TeV}$. The~analysis is performed through the characterization of the lateral profile using the radial particle density and the energy distribution of the secondary particles. In~addition, a~realistic observational $5\%$ sampling of the shower content is presented, intended to approximate the level of instrumented area typically achieved in the sparse outer regions of ground-based particle detector arrays, whose inner arrays are instead much denser. We finally devote some attention to the possibility of discriminating primaries from the shower-footprint information using the muon content. 

The paper is structured as follows. In~Section~\ref{EASphysics}, we review the physics governing EM and hadronic shower development, describe the simulation software, computational resources and dataset, and~then present the ground-level patterns (Section~\ref{pattern}), the~lateral profiles (Section~\ref{radialdensity}), the~energy distributions (Section~\ref{energydist}), the~muon content (Section~\ref{muonstarved}) and its clustering (Section~\ref{clustering}) of gamma- and proton-induced showers for~primary energies $E_{0}=[70~\mathrm{TeV}, 700~\mathrm{TeV}, 7~\mathrm{PeV}]$ and zenith angles $\theta=[15^{\circ}, 35^{\circ}]$. In~Section~\ref{sampling}, we reevaluate the main observables for a $5\%$ shower sampling;~in Section~\ref{discrimination}, we discuss the muon-to-EM particle density ratio as a gamma/hadron discriminator. Conclusions are given in Section~\ref{conclusions}. Throughout this study, we have exclusively considered electrons, muons, and~photons, including their respective antiparticles (hereafter, ``electrons'' and ``muons'' denote both particles and antiparticles).

\section{Shower~Distributions}\label{EASphysics}

The development of an EAS depends critically on the first interaction between the primary particle and the nuclei in the atmosphere. A~shower (also referred to as an ``event'' or a ``cascade''; the~symbols $\gamma$ and $p$ denote gamma-ray- and proton-initiated showers, respectively) is purely EM when it develops from a VHE photon or electron interacting with matter. This can occur either in a primary interaction when an incoming gamma ray interacts with the top of the atmosphere, or~when a VHE photon/electron, e.g.,~remnant of a previous decay process within a hadronic shower, interacts with the atmosphere. EM particles (electrons and photons) lose energy mainly through bremsstrahlung and pair production, producing cascades of lower-energy photons and electron--positron pairs; ionization losses become dominant only once particles fall below a critical energy, ultimately halting the multiplicative development of the shower. According to the model of~\citet{heitler}, in~an EM shower, all atomic processes are independent of the cross section and energy, with the latter equally distributed on each generated particle, and~collision energy losses are neglected. As~a result, the~particles are produced following a binary process that consists of successive iterations of length $l=\lambda_r\ln{2}$ each, where $\lambda_r$ is the radiation length, i.e.,\ the slant depth (grammage along its trajectory) that an electron must traverse to reduce its energy by a factor $e$ (for air $\lambda_r\approx37$ g/cm$^{2}$). After~$n$ iterations, the~number of particles is approximately $N_n=2^{n}$. This process continues until radiative and ionization losses become comparable, at~which point the shower reaches the critical energy, $\epsilon_{c}^{EM}\simeq 87$ MeV, in air. At~this stage, the~shower reaches its maximum development, corresponding to the maximum number of particles produced, $N_{max}\simeq E_{0}/\epsilon_{c}^{EM}$, typically characterized by the atmospheric depth traversed from the first interaction, $X_{\max}$.

EAS initiated by charged nuclei, such as CRs, are driven by hadronic interactions, producing large numbers of mesons and baryons. The~Heitler model has been adapted to hadronic development such that, at~each interaction length $l=\lambda_h \ln{2}$, each iteration produces the triplet ($\pi^{+}, \pi^{-}, \pi^{0}$), with~an energy partition of $E/3$ per pion, as~proposed by~\citet{MATTHEWS}. For~pions, $\lambda_h\approx120$ g/cm$^{2}$ in air in the range $10-1000$ GeV. While neutral pions feed the EM sub-showers through decay into two photons, charged pions continue to interact until the energy threshold $\epsilon_{c}^{\pi}\simeq20$ GeV is reached, at~which point they decay predominantly into muons and~neutrinos. 

Additional contributions to the EM cascade relevant for this study include muon production from photonuclear interactions and muon--antimuon pairs from VHE photons. Muon photoproduction arises from pion production in photon–air interactions through the process $\gamma+A\rightarrow A+\pi$, followed by $\pi\rightarrow\mu\nu$, while muon--antimuon pair production corresponds to the process $\gamma+A\rightarrow A+\mu^{+}\mu^{-}$. These channels become increasingly important at higher energies. These types of interaction are key to understanding the muon production in gamma- and proton-initiated showers at VHE, and~they are discussed in detail in Section~\ref{muonstarved}.

\subsection{Simulation~Dataset}\label{simulations}

A large dataset of gamma and proton MC simulations was produced. The~simulations were performed with the state-of-the-art EAS generator \texttt{CORSIKA} v7.4100, using events initiated by gamma rays and protons with primary energy $E_{0}$ in the range [$30~\mathrm{TeV}$, $10~\mathrm{PeV}$] and zenith angles $\theta$ in the interval $[0^{\circ}, 65^{\circ}]$. The~main features of this production are summarized in Table~\ref{tab:corsika}. The~dataset was generated on the computing facility of the Istituto Nazionale di Fisica Nucleare, INFN-CNAF (\url{https://www.cnaf.infn.it/}, accessed on 18 December 2026). Access to the dataset can be requested from the corresponding authors.

For high-energy hadronic interactions (defined for $E > 80~\mathrm{GeV}$) we employed QGSJetII-04 model~\citep{QGSJet}, while low-energy hadronic interactions were modeled with UrQMD~\citep{UrQMD}. The~EM component was simulated with EGS4~\citep{EGS4}. QGSJetII-04 is a standard baseline for ground-array shower simulations at these energies, and~all results in this work are shown for this hadronic interaction model. The~kinetic energy thresholds (defined with the argument \texttt{ECUTS} in \texttt{CORSIKA}’s input card) were set to $4.326\times10^{-1}~\mathrm{GeV}$ for hadrons, $4.872\times10^{-2}~\mathrm{GeV}$ for muons, and~$2.356\times10^{-4}~\mathrm{GeV}$ for both electrons and photons. The~events were generated assuming an energy spectrum $E^{-1}$ and $E^{-2}$ for gamma and proton showers, respectively, in~the ranged-energy (continuum) configurations, whereas the fixed-energy configurations use a single primary energy. The~harder spectrum for gamma rays provides enough statistics at the highest energies, where the expected gamma-ray flux is lowest, while the proton spectrum is closer to the observed CR spectrum; in any case, events can be reweighted to any target spectrum. All the quantitative results presented in this work are obtained from the fixed-energy configurations, so they do not depend on this choice. The~simulations included the geomagnetic field corresponding to the coordinates ($22.95^\circ$S, $67.68^\circ$W) in the Atacama Desert, Chile, at~an altitude of $4770~\mathrm{m\,a.s.l.}$, as~provided by the NOAA World Magnetic Model (\url{https://www.ncei.noaa.gov/products/world-magnetic-model},  accessed on 18 December 2026). More detailed settings used in these simulations, such as the atmospheric model and the longitudinal distribution flags, are reported in the representative input card of Appendix~\ref{Apinputcard}.

\begin{table}[H]
\caption{MC
 simulations dataset produced at INFN-CNAF. The~simulations were generated using fixed and ranged energy and zenith angle denoted as $E,\theta$ and $[E_{min}, E_{max}],[\theta_{min},\theta_{max}]$ columns, respectively. The~column OBSLEV corresponds to the altitude of the ground level measured in meters above the sea level. Gamma- and proton-induced showers are indicated with ID$=1,14$, respectively. $^{\dagger}$~Fixed-energy production at $\theta=15^{\circ}$ and $35^{\circ}$: a subset of 100 showers per configuration is used for the lateral profiles and energy distributions (Sections~\ref{radialdensity},~\ref{energydist} and~\ref{sampling}) as well as for the muon-to-EM density ratio (Section~\ref{discrimination}); all $10^{3}$ showers are used for the muon content (Section~\ref{muonstarved}). $^{\ddagger}$~Dedicated fixed-energy production at $\theta=15^{\circ}$, used for the containment radii (Section~\ref{pattern}), the~high-energy muon tail and its clustering (Sections~\ref{muonstarved} and~\ref{clustering}), and the receiver operating characteristic (ROC) analysis (Section~\ref{discrimination}); of these, the~$7~\mathrm{PeV}$ gamma configuration contains $5.78\times10^{4}$ showers rather than $10^{5}$, while the~remaining ones contain $\simeq$$1\times10^{5}$.}
\label{tab:corsika}
\begin{tabularx}{\textwidth}{r c c c c c c c}
\toprule
\textbf{ID} & \textbf{EVENTS} & \boldmath{$[E_{min},E_{max}]~\mathrm{PeV}$} & \boldmath{$E~\mathrm{PeV}$} & \boldmath{$[\theta_{min},\theta_{max}]~^{\circ}$} & \boldmath{$\theta~^{\circ}$ }& \boldmath{$\mathrm{OBSLEV}~\mathrm{m}$}\\
\midrule
1 & $3.88\times10^{5}$ & 0.03, 10 & - & 0,52 & - & 4770 \\
1 & $1\times10^{5}$ & 1,10 & - & 40,65 & - & 4700 \\
1 & $5\times10^{3}$ & - & 10 & 20,65 & - & 4700 \\
1 & $5\times10^{4}$ &  0.1, 10 & - & 0,65 & - & 4700 \\

1 & $1\times10^{3}$\,$^{\dagger}$ & - & 0.07, 0.7, 7 & - & 15,35 & 4770 \\
1 & $1\times10^{5}$\,$^{\ddagger}$ & - & 0.07, 0.7, 7 & - & 15 & 4770 \\
14 & $1\times10^{6}$ & 0.1,1 & - & 0,65 & - & 4700 \\
14 & $1\times10^{6}$ & 0.03, 10 & - & 0,52 & - & 4770 \\
14 & $1\times10^{5}$ & 1, 10 & - & 40,65 & - & 4700 \\
14 & $1\times10^{5}$ & 1, 10 & - & 20,65 & - & 4700 \\
14 & $1\times10^{3}$\,$^{\dagger}$ & - & 0.07,0.7, 7 & - & 15,35 & 4770 \\
14 & $1\times10^{5}$\,$^{\ddagger}$ & - & 0.07, 0.7, 7 & - & 15 & 4770 \\
\bottomrule
\end{tabularx}

\end{table}

For this study, a~subset of 100 showers per configuration, drawn from the $10^{3}$-shower fixed-energy production at $\theta=15^{\circ}$ and $35^{\circ}$ (marked $\dagger$ in Table~\ref{tab:corsika}), was used to compute the lateral profile and the energy distributions of the secondary particles at the ground level. However, to~compute the muon content produced by gamma and proton showers, we used 1000 events for a given configuration, where the larger sample is needed because the muon-number fluctuations require higher statistics. The~high-energy muon tail (Section~\ref{muonstarved}) and the gamma/hadron separation (Section~\ref{discrimination}) instead rest on the dedicated fixed-energy production of $\sim$$10^{5}$ showers per configuration (marked $\ddagger$ in Table~\ref{tab:corsika}) at $\theta=15^{\circ}$ reported in Table~\ref{tab:corsika}. We considered events with fixed primary energy and zenith angle binned as $E_{0}=[70~\mathrm{TeV}, 700~\mathrm{TeV}, 7~\mathrm{PeV}]$ and $\theta=[15^{\circ}, 35^{\circ}]$, respectively. The~analysis of the \texttt{CORSIKA} output files was processed using the Python (v3.12.6)
 package \texttt{corsikaio} (v0.4.0) (\url{https://github.com/cta-observatory/pycorsikaio}, accessed on 18 December 2026).  In~this work, we consider protons as the cosmic-ray background; heavier nuclei (He, CNO, Fe) develop even more muons and are therefore more easily rejected, so protons represent the most challenging, muon-poorest background for gamma/hadron~separation.

\subsection{Particle Pattern at the~Ground}\label{pattern}

\begin{figure}[H]
     \includegraphics[width=.55\linewidth]{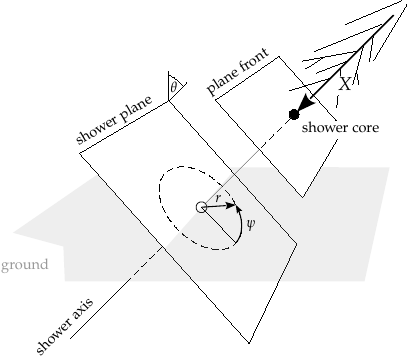}
     \caption{EAS geometry scheme. The~shower can be characterized as a sequence of successive plane fronts that remain perpendicular to the shower axis. The~shower plane is defined as the plane front that contains the shower core intersection with the ground. Figure taken from~\citep{engelmodel}.}\label{geomshower}
\end{figure}

The morphology of an EAS is determined by the interactions that take place in its core. The~cascade develops along the trajectory of the primary particle, projected onto its incident direction, until~the primary energy is fully deposited in the atmosphere. This is well known as the longitudinal profile, described by the equations developed first by~\citet{rossi_greisen}. Since the atmosphere acts approximately as a calorimeter with variable density, corresponding to about 26 radiation lengths for the full vertical atmosphere (about 16 at the $4770~\mathrm{m}$ observation level), the~resulting geometry of the shower can be described as a sequence of successive planes perpendicular to the shower axis. (This is an idealization: the actual particle front is not a plane but a curved, approximately conical surface of finite thickness, with~particles at larger core distances arriving later and with a broader time spread, a~feature that is itself exploited for gamma/hadron discrimination~\citep{arrivaltime}. For~the description of the lateral particle density adopted here, the~plane-front approximation is adequate.) The development of the shower along the plane is known as the lateral profile and is well described by the Nishimura, Kamata, and~Greisen (NKG) equations~\citep{NKequations,Gequations}. The~particle multiplication reaches its maximum at the longitudinal distance $X_{\max}$. Although~$X_{\max}$ grows only logarithmically with the primary energy~\citep{Rossi1952}, its evolution, quantified by the elongation rate $D_{10}=dX_{\max}/d\log_{10} E_{0}$, i.e.,\ the shift of $X_{\max}$ per decade of primary energy, depends on the type of primary particle. In~a gamma-initiated shower, $D_{10}=85$ g/cm$^{2}$ according to the Heitler model~\citep{heitler}. In~the case of cascades initiated by hadrons, the~elongation rate is smaller due to a larger cross section and higher particle multiplicity, and it is sensitive to the hadron mass composition. However, a~good approximation under the Heitler model that extended to hadrons~\citep{MATTHEWS} is $D_{10}^{p}=58$ g/cm$^{2}$. Hadron-induced cascades therefore reach their maximum higher in the atmosphere than gamma-induced ones of the same energy, because~the primary energy is shared among many secondaries from the first interaction, and~the smaller elongation rate makes this gap grow with energy. Figure~\ref{geomshower} schematically illustrates the geometric treatment of the particle cascade as a combination of longitudinal and lateral~development.

\begin{figure}[H]
  
\begin{adjustwidth}{-\extralength}{0cm}
   \centering
     \includegraphics[width=\linewidth]{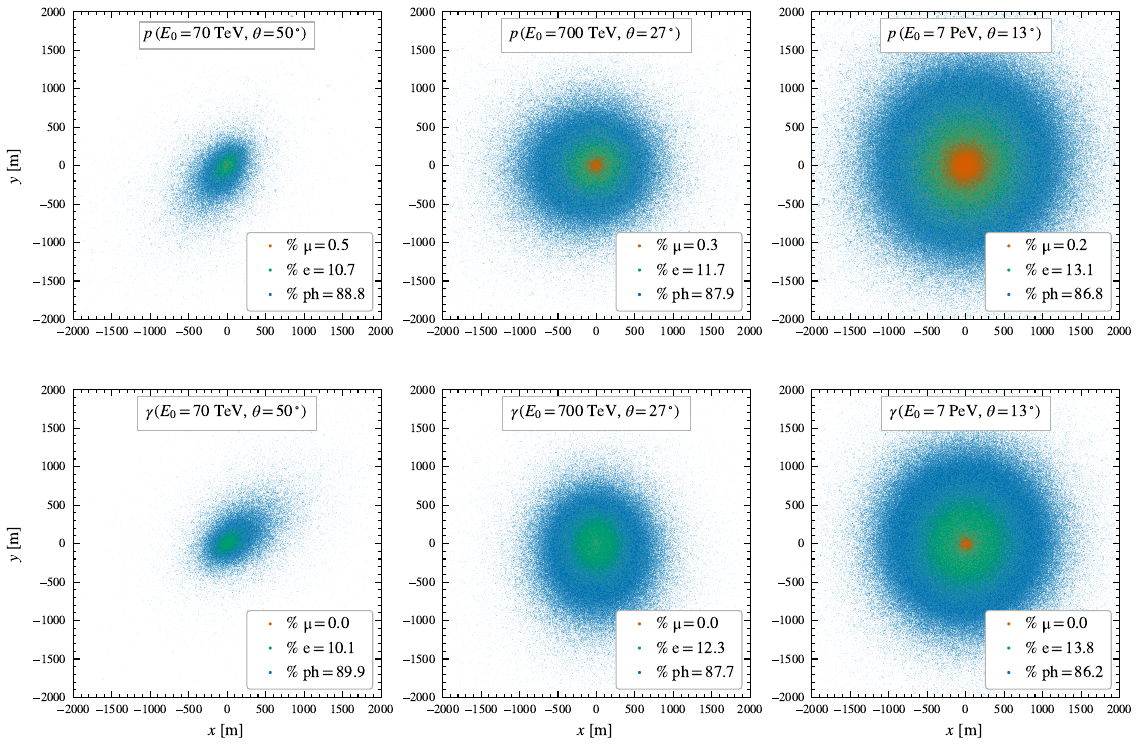}
\end{adjustwidth}
     \caption{Shower
 footprints for gamma- (bottom row) and proton-initiated (top row) events with the muon (orange), electron (green) and photon (blue) spatial distribution at an altitude of 4770 m. Each panel corresponds to a single simulated event. The~legends show their respective contribution to the shower. Two orders of magnitude in energy, up~to a few PeV, and~three zenith angles from low to very inclined are shown to visualize the different footprint~morphologies.}\label{footprints}
\end{figure}

Figure~\ref{footprints} shows the ground footprints of gamma- and proton-initiated showers, with~the muon, electron and photon spatial distributions, for~three configurations in primary energy and zenith angle. For~near-vertical showers (right column of Figure~\ref{footprints}), the~mean footprint is circular and azimuthally symmetric. Hadronic showers are expected to fluctuate more around this mean, owing to their sub-shower structure; at the scale of Figure~\ref{footprints}, this is hardly visible in the EM component, which dominates the footprint, and~appears mainly in the muon component (Appendix~\ref{Apfootprints}), where it is exploited by the $LC_m$ estimator (Section~\ref{discrimination}). This symmetry gradually distorts into an elliptical shape as the inclination increases. These ground patterns extend the preliminary characterization of PeV showers presented in~\citet{SWGO:2023jdh}. When comparing these patterns, we observe that the number of particles at the ground level increases with energy, as~expected. For~example, in~the case of the proton-shower footprints, the~total number of particles (EM particles plus muons) is of the order of $\sim$$10^{5}, 10^{6}, 10^{7}$ for $E_{0}=70~\mathrm{TeV}$, $700~\mathrm{TeV}$, $7~\mathrm{PeV}$, respectively, in~line with the Heitler estimate $N_{max}\simeq E_{0}/\epsilon_{c}^{EM}$ reduced by the attenuation between shower maximum and the observation level. Furthermore, it can be observed that proton-induced shower footprints exhibit a larger number of muons compared to gamma ones for all inclinations. Considering only pions, and~ignoring the production of heavier mesons that could contribute to muon production, the~total number of muons of a proton with primary energy $E_{0}$ follows the Heitler--Matthews scaling $N_{\mu}^{p}=(E_{0}/\epsilon_{c}^{\pi})^{\beta}$~\citep{MATTHEWS}, where $\epsilon_{c}^{\pi}\approx20~\mathrm{GeV}$ is the charged-pion critical energy, below~which pions decay to muons rather than re-interact, and~$\beta=\ln N_{\rm ch}/\ln N_{\rm tot}\approx0.9$ is set by the charged ($N_{\rm ch}$) and total ($N_{\rm tot}$) pion multiplicities per interaction, because~the neutral pions decay into photons ($\pi^{0}\to\gamma\gamma$) that feed the EM cascade instead of producing~muons.

\begin{figure}[H]
   
\begin{adjustwidth}{-\extralength}{0cm}
  \centering
     \includegraphics[width=0.49\linewidth]{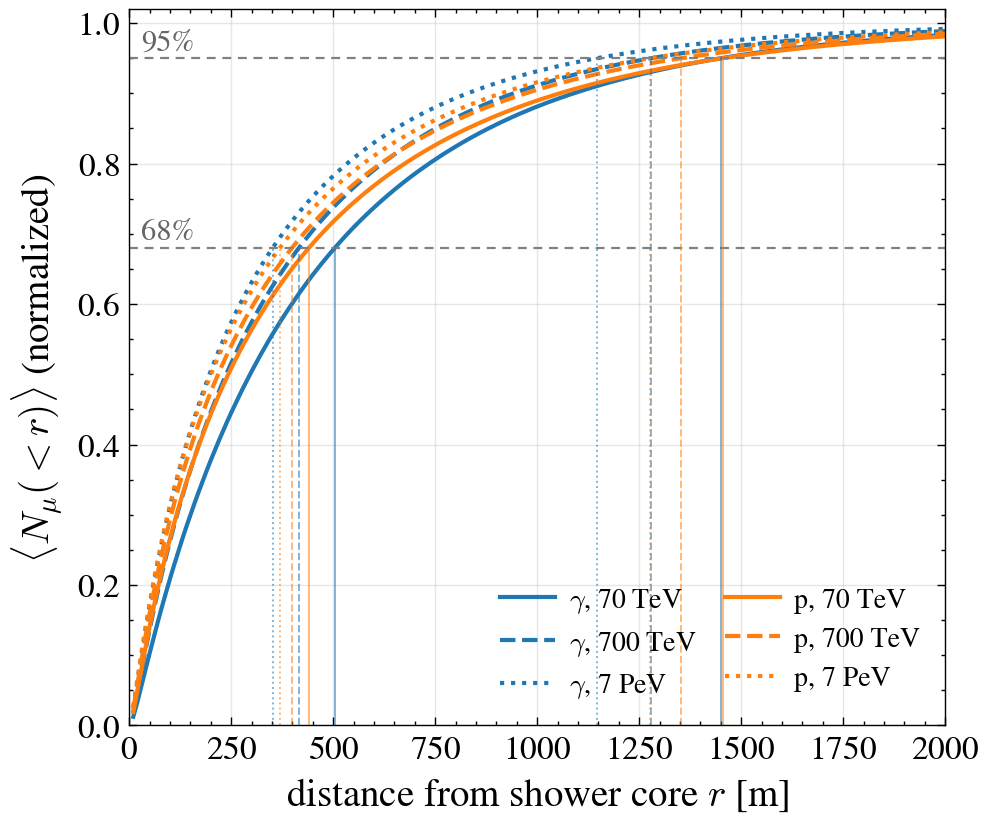}
     \hfill
     \includegraphics[width=0.49\linewidth]{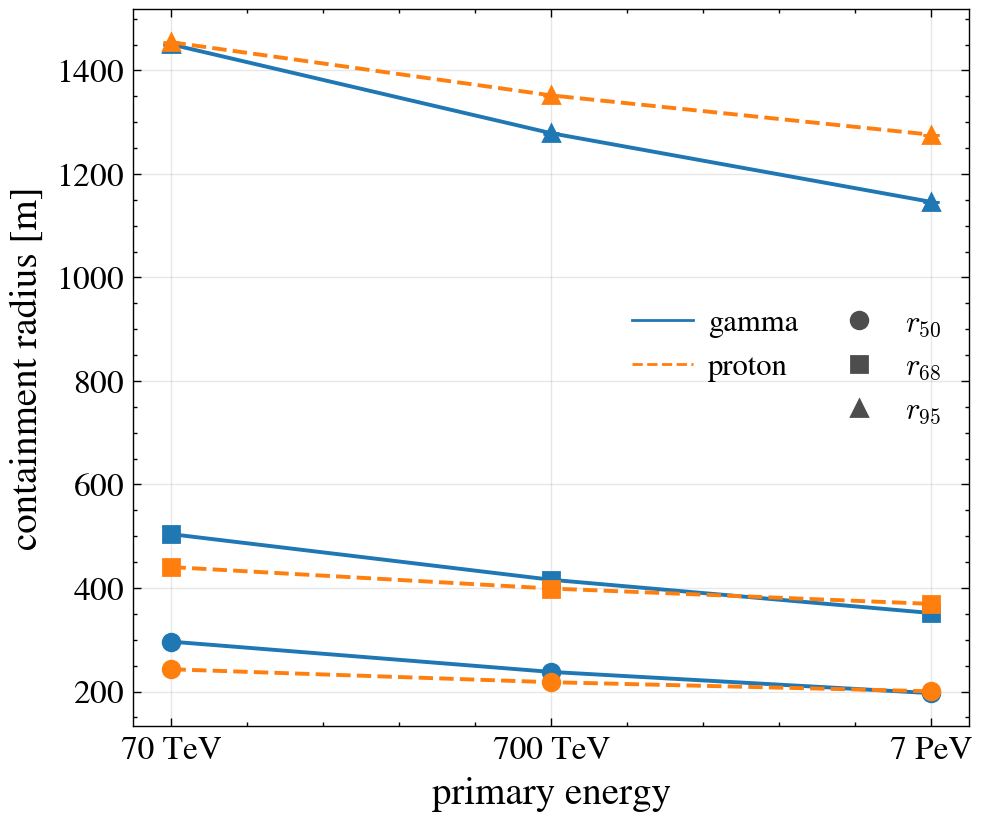}
\end{adjustwidth}
     \caption{(\textbf{Left}):
 Mean cumulative muon distribution $\langle N_{\mu}(<r)\rangle$ at the ground level, normalized to the total muon content of the event, for~gamma- (blue) and proton-induced (orange) showers at $\theta=15~^{\circ}$ and primary energies $E_0=70~\mathrm{TeV}$ (solid), $700~\mathrm{TeV}$ (dashed) and $7~\mathrm{PeV}$ (dotted); the horizontal lines mark the $68\%$ and $95\%$ containment levels and the vertical drops the corresponding radii $r_{68}$ and $r_{95}$. (\textbf{Right}): The containment radii $r_{50}$, $r_{68}$ and $r_{95}$ as a function of primary energy, with~$68\%$ bootstrap~uncertainties.}\label{fig:nmu}
\end{figure}

Figure~\ref{fig:nmu} (left) presents the mean cumulative muon distribution $\langle N_{\mu}(<r)\rangle$, normalized to the total muon content of the event, computed for the three primary energies at $\theta=15^{\circ}$. It shows that the two primaries share a broadly similar radial shape. This is expected, since in both cases the muons originate from the decay of charged pions, produced in the hadronic core for proton primaries, and~through photoproduction for gamma primaries, so that the transverse kinematics, and~hence the shape of the resulting lateral distribution, are essentially the same. What changes by more than an order of magnitude is the number of muons (Figure~\ref{fig:nmu}, left), reflecting the far larger number of charged pions produced in hadronic showers. The~residual shape differences are small and follow a clear energy trend (Figure~\ref{fig:nmu}, right, and~Table~\ref{tab:containment}). At~low energy, the muons of gamma showers are spread slightly wider than those of protons: at $70~\mathrm{TeV}$ and $\theta=15^{\circ}$, the $68\%$ containment radius is $r_{68}=504.0\pm0.5~\mathrm{m}$ for gammas against $440.5\pm0.3~\mathrm{m}$ for protons. This difference shrinks with primary energy and reverses by $7~\mathrm{PeV}$, where at $\theta=15^{\circ}$, the gamma radius is the smaller of the two, with $351.7\pm0.2~\mathrm{m}$ against $369.3\pm0.1~\mathrm{m}$; with the $\sim$$10^{5}$-shower production, this crossing is resolved well beyond the uncertainties. At~$\theta=35^{\circ}$, where only the smaller sample is available, the~two radii coincide within the errors ($464\pm5~\mathrm{m}$ against $463\pm4~\mathrm{m}$); the trend with energy is the same as at $\theta=15^{\circ}$, but~the statistics there do not allow the crossing to be resolved. The~muon tail, in~contrast, is heavier for protons at every energy and zenith, i.e.,\ a larger fraction of the proton muons lies far from the shower core relative to the bulk of the distribution, as~reflected by the ratio $r_{95}/r_{68}$, which is systematically larger for protons ($3.1$--$3.5$) than for gammas ($2.5$--$3.3$). This clarifies an earlier statement of ours in~\citet{SWGO:2023jdh}. (That earlier picture reflects the absolute muon numbers seen by a finite array, not the normalized profile shape: because gamma showers contain far fewer muons, a~sparse array records essentially none at large radii even though the two normalized distributions are nearly identical, a~limited-sampling effect confined to the tails.) In absolute terms, at~any given radius, the muon density of proton showers remains more than one order of magnitude higher than that of gamma showers. Appendix~\ref{Apfootprints} complements this with vertical ($\theta=0~^{\circ}$) gamma- and proton-induced EAS at additional energies ($1~\mathrm{TeV}$--$10~\mathrm{PeV}$): the ground-pattern footprints, resolved into their muon, EM and hadronic contributions, and~the mean lateral distributions from~\citet{Guercio2022}, benchmarked against the simulations of~\citet{Parsons_2019}.

\begin{table}[H]
\caption{Muon
 lateral containment radii $r_{50}$, $r_{68}$, $r_{95}$ [m] of the normalized cumulative muon distribution $\langle N_{\mu}(<r)\rangle$ (Figure~\ref{fig:nmu}), for~gamma- and proton-induced showers at $\theta=15^{\circ}$ and $35^{\circ}$ and the three primary energies. Uncertainties are $68\%$ confidence intervals from a bootstrap over showers. The~$\theta=15^{\circ}$ values come from the $\sim$$10^{5}$-shower fixed-energy production ($\ddagger$ in Table~\ref{tab:corsika}) and are therefore $25$ times more precise than the $\theta=35^{\circ}$ ones, which rest on the earlier, much smaller sample; the two sets are computed with the same definition and binning, and~where they overlap they agree within $2\sigma$. The~larger $r_{95}/r_{68}$ for protons at every energy and zenith signals a more extended muon~tail.}\label{tab:containment}
\begin{adjustwidth}{-\extralength}{0cm}
\small
\begin{tabularx}{\fulllength}{l ccc ccc ccc}
\toprule
 & \multicolumn{3}{c}{\textbf{\boldmath{$r_{50}$ [m]}}} & \multicolumn{3}{c}{\textbf{\boldmath{$r_{68}$ [m]}}} & \multicolumn{3}{c}{\textbf{\boldmath{$r_{95}$ [m]}}} \\
\cmidrule{2-10}
\textbf{Primary} & \textbf{70 TeV} & \textbf{700 TeV} & \textbf{7 PeV} & \textbf{70 TeV} & \textbf{700 TeV} & \textbf{7 PeV} & \textbf{70 TeV} & \textbf{700 TeV} & \textbf{7 PeV} \\
\midrule
\multicolumn{10}{c}{\textit{$\theta=15^{\circ}$}}\\
\midrule
$\gamma$ & $296.3\pm0.4$ & $237.8\pm0.2$ & $196.9\pm0.1$ & $504.0\pm0.5$ & $415.9\pm0.2$ & $351.7\pm0.2$ & $1450\pm1$ & $1279\pm1$ & $1146\pm1$ \\
$p$      & $243.0\pm0.2$ & $218.0\pm0.1$ & $200.5\pm0.1$ & $440.5\pm0.3$ & $399.0\pm0.2$ & $369.3\pm0.1$ & $1454\pm1$ & $1352\pm1$ & $1276\pm1$ \\
\midrule
\multicolumn{10}{c}{\textit{$\theta=35^{\circ}$}}\\
\midrule
$\gamma$ & $447\pm15$ & $331\pm5$ & $268\pm3$ & $713\pm18$ & $557\pm7$ & $464\pm5$ & $1816\pm47$ & $1574\pm21$ & $1396\pm10$ \\
$p$      & $308\pm6$  & $273\pm5$ & $256\pm3$ & $553\pm9$  & $493\pm8$ & $463\pm4$ & $1703\pm18$ & $1580\pm16$ & $1508\pm10$ \\
\bottomrule
\end{tabularx}
\end{adjustwidth}
\end{table}

\subsection{Lateral Profile at the~Ground}\label{radialdensity}

\begin{figure}[H]
     \includegraphics[width=.75\linewidth]{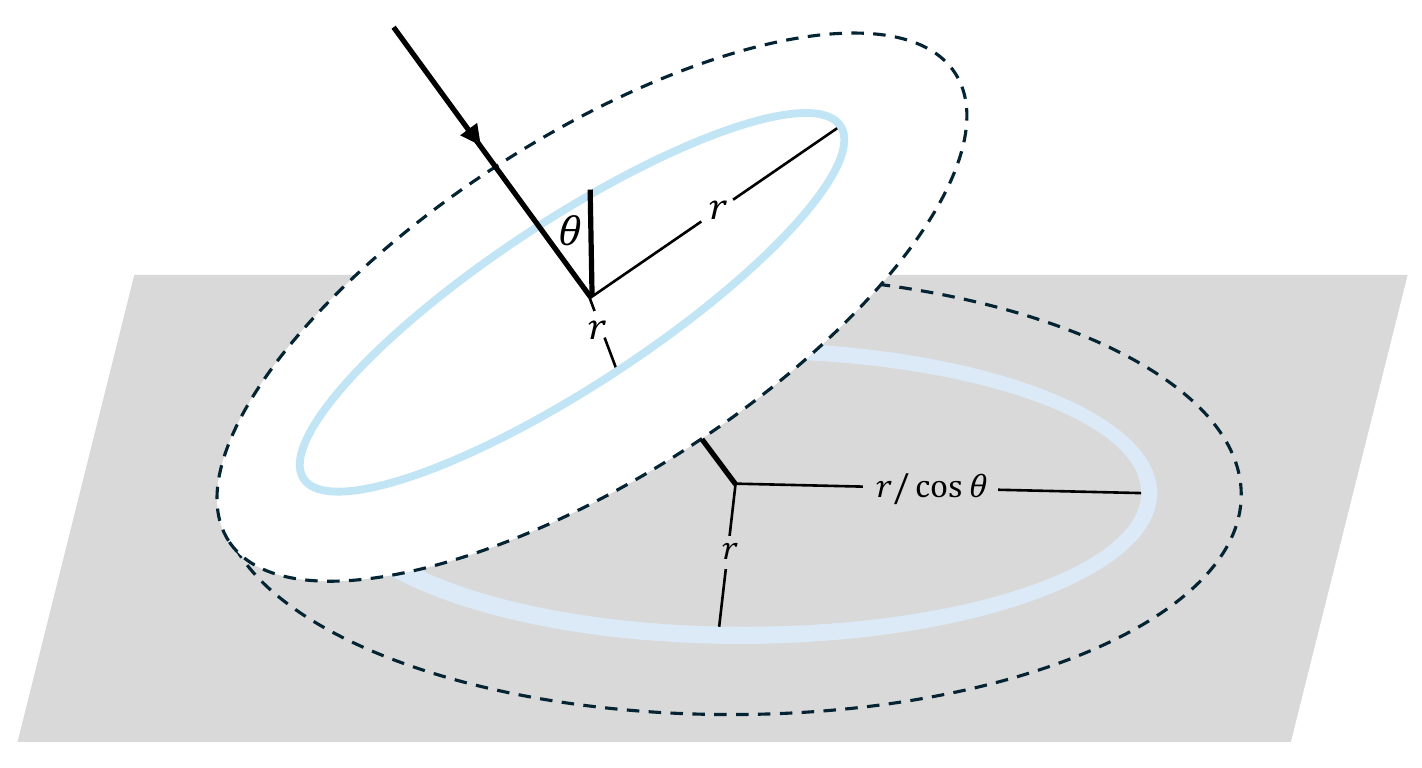}
     \caption{Geometric approximation considered to project an inclined shower into the ground plane, resulting in an ellipse with semi-major axes $a=R/cos(\theta)$ and semi-minor axes $b=R$, where $R$ is the radius of the shower front plane. The~light blue annulus corresponds to the radial bin used to compute the particle density, fixed to a width $\Delta r = 100$ m. For~the case of elliptical projection, this radial bin is measured along the semi-minor~axis.}\label{shower_proj}
\end{figure}

We use the spatial distribution of muons, electrons, and~photons at the ground level to obtain their lateral profile calculating the particle density as a function of the radial distance from the shower core. To~do this, we focus on counting the number of particles that arrived within the annuli of radial width $\Delta r = (r_{>}-r_{<})$, where $r_{>(<)}$ is the outer (inner) radius measured from the shower core at the ground. An~inclined shower front projects onto the ground as an ellipse with semi-major and semi-minor axes $a=R/\cos\theta$ and $b=R$ (Figure~\ref{shower_proj}). This purely geometric projection neglects the different atmospheric depth traversed by particles reaching the ground on the early and late sides of the shower, whose different attenuation breaks the azimuthal symmetry and increases with zenith angle~\citep{Dova2003}. Since the densities are averaged over azimuth within each annulus, this asymmetry is largely averaged out at $\theta=35^{\circ}$, but~a more refined treatment would be required at larger zenith angles. For~$\theta=35^{\circ}$, we therefore use elliptical annuli of area $A=\pi(b_{>}^{2}-b_{<}^{2})/\cos\theta$, the~radial coordinate being the semi-minor axis $b$, i.e.,\ with the radius in the shower plane. For~$\theta=15^{\circ}$, where $1/\cos\theta\simeq1.04$, circular annuli $A=\pi(r_{>}^{2}-r_{<}^{2})$ are used; recomputing the $70~\mathrm{TeV}$ densities with elliptical annuli changes them by less than $8\%$ and the muon-to-EM ratio by a few percent, well below the differences between primaries discussed here. The~annulus width is fixed to $\Delta r=100~\mathrm{m}$. To~estimate the particle density as a function of radius, we bin a total circular surface of radius $R=3000~\mathrm{m}$ at the ground level. The~particle density for the $i$-th bin is computed as $\rho_{i}=N_{i}/A_{i}$, where $N_{i}$ is the number of muons, electrons, or~photons arriving within an annulus of area $A_{i}$. 

\begin{figure}[H]
   
\begin{adjustwidth}{-\extralength}{0cm}
  \centering
     \includegraphics[width=\linewidth]{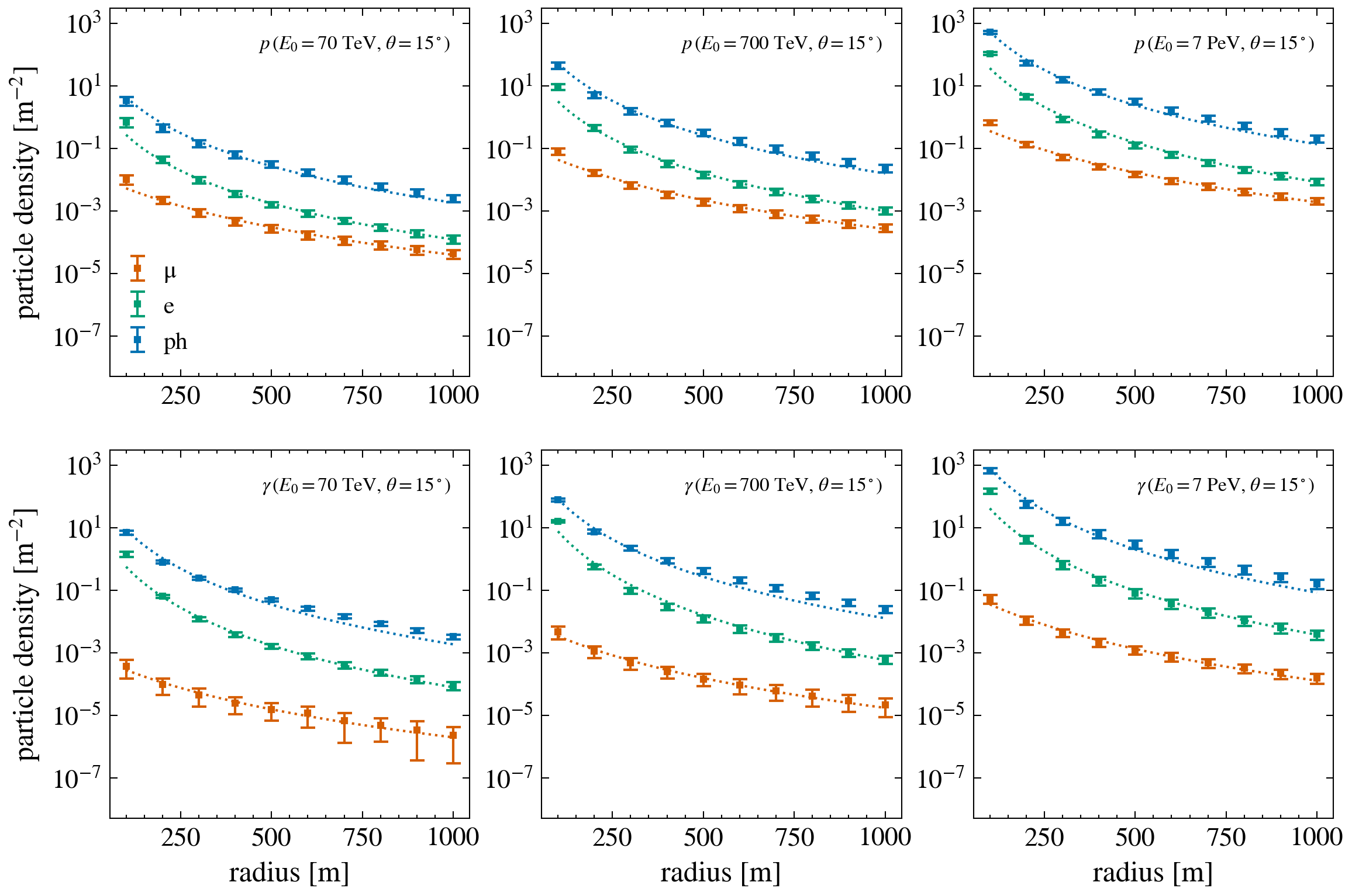}
\end{adjustwidth}
     \caption{Muon, electron and photon density as functions of the radial distance from the core at the ground level, for~$100$ proton- (top row) and $100$ gamma-induced (bottom row) showers with zenith angle $\theta=15~^{\circ}$. Primary energy increases from left to right: 70 TeV, 700 TeV, and~7 PeV. A~radial bin based on circular annulus of 100 m width was considered. The~dotted lines show the fit of Equation~(\ref{eq:ldf}).}\label{radialdensity15}
\end{figure}

In~Figure~\ref{radialdensity15}, the~muon, electron, and~photon lateral profiles for events with a zenith angle of $15^{\circ}$ are shown. The~top row reports densities for proton primaries and the bottom row reports densities for gamma primaries. From~left to right, the~energy increases from 70 TeV to 700 TeV to 7 PeV. As~expected, we see an increase in particle densities as the primary energy increases. In~all cases, secondary photons are more abundant than muons and electrons (It can be anticipated that for most water-based EAS detectors, photons and electrons are not distinguishable as high-energy photons immediately undergo pair production in water.). All distributions show a remarkably similar trend; however, the~muon density is approximately one order of magnitude higher in proton-initiated showers than in gamma-initiated showers. This comparison is made at equal primary energy, whereas a detector compares showers of similar reconstructed energy, i.e.,~of similar EM size at ground. Since a proton transfers only part of its energy to the EM component (Section~\ref{EASphysics}), a~proton shower matching a gamma shower in EM size has a higher primary energy and therefore even more muons: the equal-energy comparison tends to underestimate the muon contrast between the two primaries. These lateral profiles complement the mean lateral distributions presented in~\citet{SWGO:2023jdh}, here resolved for individual primary energies and zenith angles. We also observed that events with an angle $\theta=35^\circ$ exhibit similar lateral profiles, as can be seen in Figure~\ref{radialdensity35} annexed in Appendix~\ref{Apinclined}.

We fit each lateral density profile with the NKG functional form of the lateral distribution function (LDF), also adopted by ground arrays such as KASCADE and HAWC%
~\citep{KASCADEldf,HAWCldf},
\begin{equation}
\rho(r) = p_0\,\left(\frac{r}{R}\right)^{-p_1}\left(1+\frac{r}{R}\right)^{-p_2},
\label{eq:ldf}
\end{equation}
where $r$ is the distance from the shower axis and $R$ a scale radius. Over~the analyzed range ($100$--$1000~\mathrm{m}$), the data constrain only the combinations $p_0R^{p_1}$ and $p_2/R$, so the scale radius $R$ and the inner exponent $p_1$ cannot be fitted jointly with $p_2$ and are held fixed. We take the Moli\`ere radius $R=r_M\simeq120~\mathrm{m}$ for the EM components ($e$, ph) and the Greisen radius $R=r_g=320~\mathrm{m}$ for muons. For~the EM components, we set $p_1=2-s\simeq1$, the~NKG value for a lateral shower age $s=3X/(X+2X_{\max})\simeq1$. At $4770~\mathrm{m\,a.s.l.}$, the slant depth ($X\simeq605$--$715~\mathrm{g\,cm^{-2}}$ for $\theta=15^{\circ}$--$35^{\circ}$, the~vertical $\sim16\lambda_r$ at this altitude divided by $\cos\theta$, where $\lambda_r\approx37~\mathrm{g\,cm^{-2}}$ is the radiation length in air) is close to the depth of maximum ($X_{\max}\simeq500$--$670~\mathrm{g\,cm^{-2}}$ over $70$~TeV--$7$~PeV), so the ground lies near the shower maximum. For~muons, which do not develop an EM cascade, we adopt the Greisen limit $p_1=0$, leaving only $p_0$ and $p_2$ as free parameters. The~fitted values for the $\theta=15^\circ$ profiles are reported in Table~\ref{tab:ldf_params} (Appendix~\ref{Apldf}), corresponding to the profiles shown in Figure~\ref{radialdensity15}. The~$\theta=35^\circ$ profiles are presented in Figure~\ref{radialdensity35} (Appendix~\ref{Apinclined}).

Because the individual exponents are partly correlated, we report the particle densities at a few reference radii and the local logarithmic slope $\beta(r)\equiv-\,\mathrm{d}\ln\rho/\mathrm{d}\ln r = p_1 + p_2\,(r/R)/(1+r/R)$, a~single well-determined shape parameter, in~Table~\ref{tab:ldf_density} (Appendix~\ref{Apldf}). We also verified that the alternative form $\mathrm{d}N/\mathrm{d}R=p_0\,e^{-p_1 R^{p_2}}$ used in our earlier work,~\citet{SWGOLO}, describes the same profiles but with less stable parameters over this radial~range.

The fitted parameters follow clear trends. The~outer slope $p_2$ increases with primary energy for every species, i.e.,\ the profiles steepen with energy; and at fixed $R$, the EM profiles of gamma showers are steeper than those of protons, reflecting the compact EM core of a purely EM cascade against the broader halo fed by the proton hadronic core. The~muon density is more than an order of magnitude higher for protons than for gammas at every radius, the~single largest difference between the two primaries, while the EM densities are comparable. Inclined cascades ($\theta=35^{\circ}$) yield slightly broader profiles, stretched by the projection onto the ground, but~preserve the same species hierarchy and energy~dependence.

\subsection{Particle Energy Distribution at Ground~Level}\label{energydist}

The energy distribution of electrons, muons, and~photons at the ground level can be computed straightforwardly from MC simulations using their momentum components. Due to their ultra-relativistic motion, we compute the energy as $\epsilon=pc$, where $p$ is the total momentum of the particle and $c$ is the speed of light in the vacuum. The~total momentum is calculated as $p=(p_{x}^{2}+p_{y}^{2}+p_{z}^{2})^{1/2}$ from the three momentum components provided by \texttt{CORSIKA} for each particle reaching the observation~level.

\begin{figure}[H]

\begin{adjustwidth}{-\extralength}{0cm}
\centering
\includegraphics[width=\linewidth]{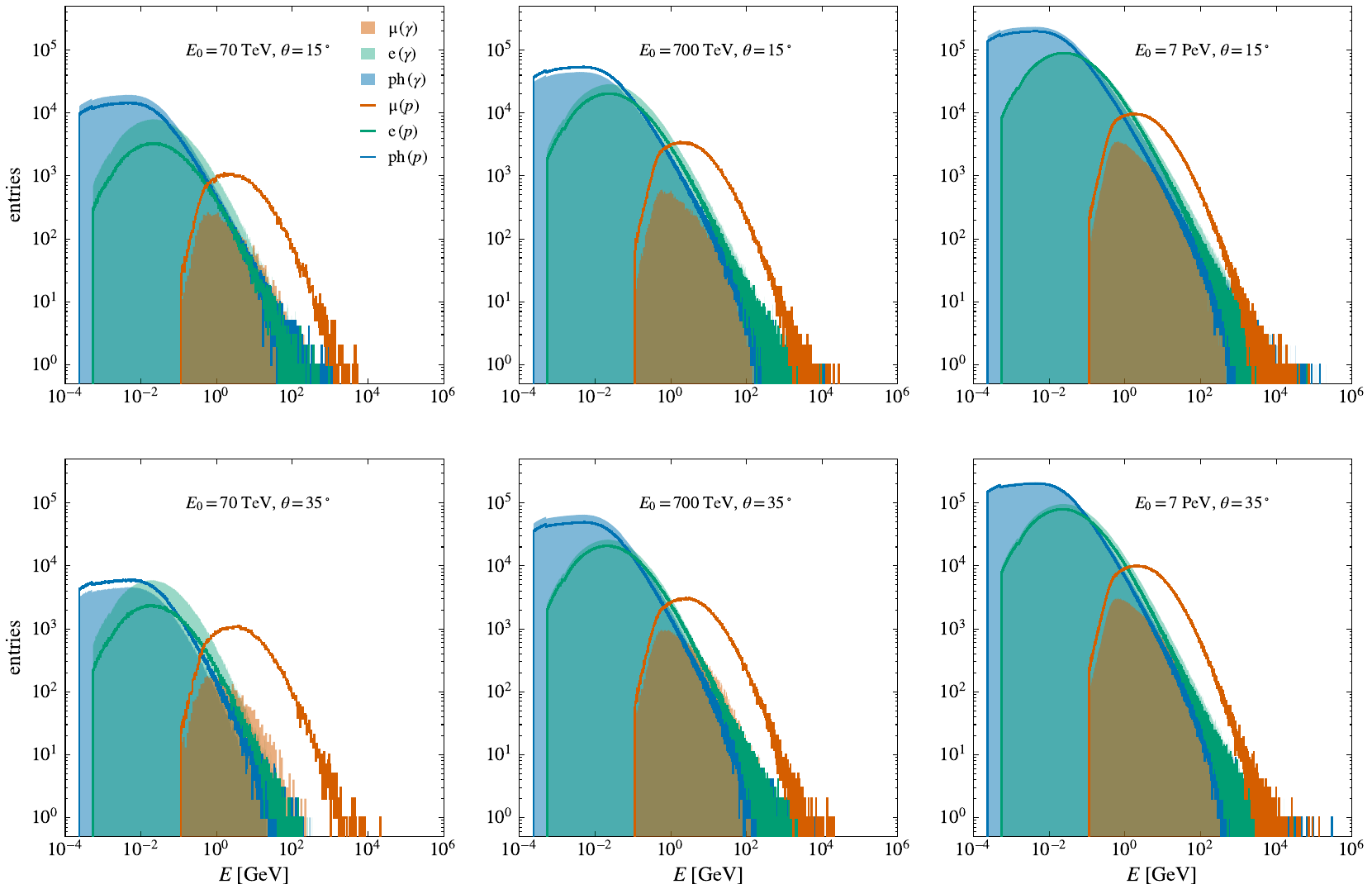}
\end{adjustwidth}
 \caption{Muon,
 electron and photon energy distributions at the ground level computed for 100 gamma- and 100 proton-initiated events for primary energies equal to $70~\mathrm{TeV}$, $700~\mathrm{TeV}$, $7~\mathrm{PeV}$; and inclination at $15~^{\circ}$ (\textbf{top}) and~$35~^{\circ}$ (\textbf{bottom}).}\label{fig:energy_dist} 
\end{figure}

The energy distributions for each secondary particle are shown in Figure~\ref{fig:energy_dist} averaged over 100 gamma- and proton-initiated showers with inclinations $\theta=15~^{\circ}$ and~$35~^{\circ}$ ($\dagger$ in Table~\ref{tab:corsika}), extending to individual primary energies the energy spectra reported in~\citet{SWGO:2023jdh}. The~distributions are very similar across particle species, primaries, and~energies and resemble a log-normal distribution or a negative Binomial. The~most energetic particles are muons, while photons are less energetic. One can also foresee that some degree of primary particle separation can be attained using the muon energy distribution, since muons in proton showers are on average about two to three times more energetic than in gamma showers (Table~\ref{tab:energy_dist}). Exploiting this requires a detector with some sensitivity to the muon energy. (In a water-Cherenkov detector, a through-going muon yields a signal proportional to its track length rather than to its energy, so the energy information must come, e.g.,~from absorber layers or shielding that set one or more energy thresholds, as~in buried muon detectors.)

\vspace{-6pt}

\begin{table}[H]
\caption{Mean muon, electron, and~photon energy at ground level ($4770~\mathrm{m\,a.s.l.}$) extracted from distributions of Figure~\ref{fig:energy_dist}.}\label{tab:energy_dist}
\begin{tabularx}{\textwidth}{LCCC}
\toprule
\boldmath{$E_{0},\theta$} & \boldmath{$\langle E_{\mu}^{\gamma}\rangle,\langle E_{\mu}^{p}\rangle$} & \boldmath{$\langle E_{\text{e}}^{\gamma}\rangle,\langle E_{\text{e}}^{p}\rangle$} & \boldmath{$\langle E_{\text{ph}}^{\gamma}\rangle,\langle E_{\text{ph}}^{p}\rangle$}\\
 & \textbf{[GeV]} & \textbf{[MeV]} & \textbf{[MeV]}\\
\midrule
$70~\mathrm{TeV}$, $15~^{\circ}$ & $3.7,\;10.8$ & $200$ & $100$ \\
$70~\mathrm{TeV}$, $35~^{\circ}$ & $3.9,\;13.2$ & $100$ & $30$\\
$700~\mathrm{TeV}$, $15~^{\circ}$ & $3.8,\; 9.9$ & $200$ & $100$ \\
$700~\mathrm{TeV}$, $35~^{\circ}$ & $5.1,\; 10.9$ & $200$ & $40,\;50$\\
$7~\mathrm{PeV}$, $15~^{\circ}$ & $3.9,\; 9.0$  & $400,\;300$ & $100$ \\
$7~\mathrm{PeV}$, $35~^{\circ}$ & $4.0,\; 9.8$ & $200$ & $60,\;50$\\
\bottomrule
\end{tabularx}
\end{table}

In Table~\ref{tab:energy_dist}, we report the mean energy of muons, electrons, and~photons shown in Figure~\ref{fig:energy_dist}. The~mean muon energy $\langle E_{\mu} \rangle$ differs noticeably between the two primaries, being systematically lower for gammas than for proton ones in all energies and inclinations, ranging from 3.7 to $5.1~\mathrm{GeV}$ for the former and from 9.0 to $13.2~\mathrm{GeV}$ for the latter (see Table~\ref{tab:energy_dist}). The~muon lateral profile shown in Section~\ref{radialdensity}, together with $\langle E_{\mu} \rangle$, confirms the muons as a differentiating parameter useful for discriminating the primary particle. On~the other hand, at~$\theta=15^{\circ}$, the mean electron energy $\langle E_{e}\rangle$ is $0.2~\mathrm{GeV}$ for both primaries at 70 and $700~\mathrm{TeV}$, while at $7~\mathrm{PeV}$, it increases slightly to $0.4~\mathrm{GeV}$ for gammas and $0.3~\mathrm{GeV}$ for protons. The~mean photon energy $\langle E_{\text{ph}} \rangle$ is $0.1~\mathrm{GeV}$ for both primaries at all three energies when $\theta=15~^{\circ}$. For~inclined events ($\theta=35~^{\circ}$), we note a slight variation in the mean photon energy being of magnitude $0.01~\mathrm{GeV}$ when the primary energy is equal to $700~\mathrm{TeV}$ and $7~\mathrm{PeV}$. It is also remarkable that gamma-initiated events can produce very few
muons whose energy reaches the multi-TeV scale and, in~rare cases, tens of TeV or more, as~can be seen in the tail of the muon energy distribution of Figure~\ref{fig:energy_dist} (right column, orange filled histogram). We quantify the rate of this high-energy muon tail in Section~\ref{muonstarved}.

\subsection{Muon Content in Gamma- and Proton-Induced~Showers}\label{muonstarved}

The tracking of muons at ground level is key in determining whether the primary particle is a gamma-ray or a hadron, as~shown in Sections~\ref{radialdensity} and ~\ref{energydist}. However, interactions between the primary particle and the air nuclei at energies higher than those used in accelerators can lead to fluctuations in the number of muons produced, as~discussed by~\citet{muoncontent}. In~the case of proton-initiated showers, fluctuations in the muon content are due to the extrapolations of hadronic models to higher energies of those tested in accelerators. In~order to correct the hadronic models, proton--proton cross sections are inferred using measurements of the shower $X_{\max}$ from real data obtained by CR observatories~\citep{PierreAugerpp, telescopearraypp}.

In the case of gamma-initiated showers, muons are produced through photonuclear interaction, whose cross section at ultra-high energies was computed by~\mbox{\citet{hadronicphoton}}. Here, the~cross section for photon--proton interaction is characterized by a hadron-like behavior: a VHE photon can fluctuate into a hadronic state (e.g.,~a $\rho^0$ meson) that then interacts strongly with the nucleus, as~in the Vector Meson Dominance model~\citep{VMDsakurai}. In~particular, the~dominant channel is charged-pion photoproduction $\gamma+A\rightarrow\pi+A$ (followed by pion decay into muons), a~process whose probability is suppressed by an order $\alpha\sim1/137$ relative to typical hadronic cross sections~\cite{hadronicmodels}, but~becomes uncertain above $E_{0}\geq 100$ TeV, since colliders data only constrain photon--proton interactions up to $\sqrt{s} \approx 200$ GeV~\citep{gpcrossec1, gpcrossec2}. Proton--proton collisions at $\sqrt{s}=13$ TeV at the LHC now probe the very-forward phase space most relevant to air-shower development, through the LHCf~\citep{LHCf13TeV} and FASER~\citep{FASERnu2023} experiments. A~subdominant channel, direct muon-pair production $\gamma+A\rightarrow A+\mu^{+}\mu^{-}$, also contributes; while photoproduction dominates the total muon multiplicity, pair-produced muons have a flatter energy spectrum and become a significant fraction of the muon rate above $E_{\mu}\geq1$ TeV, as~shown by~\citet{STANEVmupairs}, making this channel relevant to the high-energy muon tail produced by primary gammas with PeV~energies. 

\begin{figure}[H]
     \includegraphics[width=0.75\linewidth]{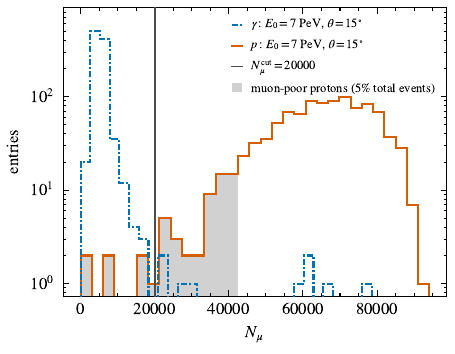}
     \caption{Muon
 content for 1000 gamma- and 1000 proton-initiated EASs with primary energy \mbox{$E_{0}=7~\mathrm{PeV}$} and zenith angle $\theta=15~^{\circ}$. The~average number of muons in proton events is $\langle N_{\mu}^{p}\rangle=6.5\times 10^{4}$, consistent with $\langle N_{\mu}^{p}\rangle\propto E_{0}^{\beta}$, where $\beta<1$. For~gamma showers, the~average number of muons is $\langle N_{\mu}^{\gamma}\rangle=5.8\times10^{3}$. The~gray bars indicate the muon-poor proton events, defined as the $5\%$ of proton showers with the lowest muon~content.}\label{muoncontent}
\end{figure}

This can be observed in Figure~\ref{muoncontent}
 that shows the muon distribution for 1000 events of gamma- and proton-initiated showers with primary energy $7~\mathrm{PeV}$ and zenith angle $15^{\circ}$. In~the figure, gamma-initiated events that produce a higher number of muons, corresponding to the tail of the muon distribution of gamma events, cannot be distinguished from proton-initiated showers. Additionally, some proton events exhibit a low muon content, which can lead to a misclassification of them as gamma-initiated ones as noted in the left tail of the muon distribution for the proton showers. These muon-poor protons were selected as the $5\%$ with the lowest $N_{\mu}^{p}$ of the total proton events (see the gray bars of Figure~\ref{muoncontent}). This $5\%$ threshold is adopted as a working definition; in a real analysis, the cut would instead be driven by the required gamma/hadron separation, quantified below through the false-to-true primary~ratios. 

The distributions shown in Figure~\ref{muoncontent} are characterized by an average number of muons $\langle N_{\mu}^{\gamma}\rangle=5.8\times10^{3}$, as well as~a standard deviation $\sigma_{\mu}^{\gamma}=4.8\times10^{3}$ for gamma-induced showers. In~the case of proton events, the~average number of muons corresponds to $\langle N_{\mu}^{p}\rangle=6.5\times 10^{4}$ with a standard deviation $\sigma_{\mu}^{p}=1.3\times10^{4}$. Additionally, we used a cut $N_{\mu}^{\text{cut}}=2\times 10^{4}$ to determine the ratio of a false primary to a true primary, where the false primary corresponds to a misclassified gamma or proton based on its muon content. In~particular, for~any entry $<N_{\mu}^{\text{cut}}$, the ratio of a false gamma (orange entries) to a true gamma (blue entries) is $7\times10^{-3}$, while for any entry $\geq N_{\mu}^{\text{cut}}$, the ratio of a false proton (blue entries) to a true proton (orange entries) corresponds to $9\times10^{-3}$. We also see that for events with $\theta=35^{\circ}$, and~using the same $N_{\mu}^{\text{cut}}$, there is no significant change in the ratio of the true primary to the false primary, as shown in Figure~\ref{muoncontent35} of Appendix~\ref{Apinclined}. We note that these absolute muon numbers and,~in particular, the muon-poor proton fraction and the false-to-true primary ratios carry a systematic uncertainty from the hadronic interaction model, as~they are governed by the fluctuations in the muon content~\citep{muoncontent}; the qualitative gamma/proton separation, which relies on the order-of-magnitude difference in muon number, is instead robust against this~choice.

\begin{figure}[H]
     \includegraphics[width=0.8\linewidth]{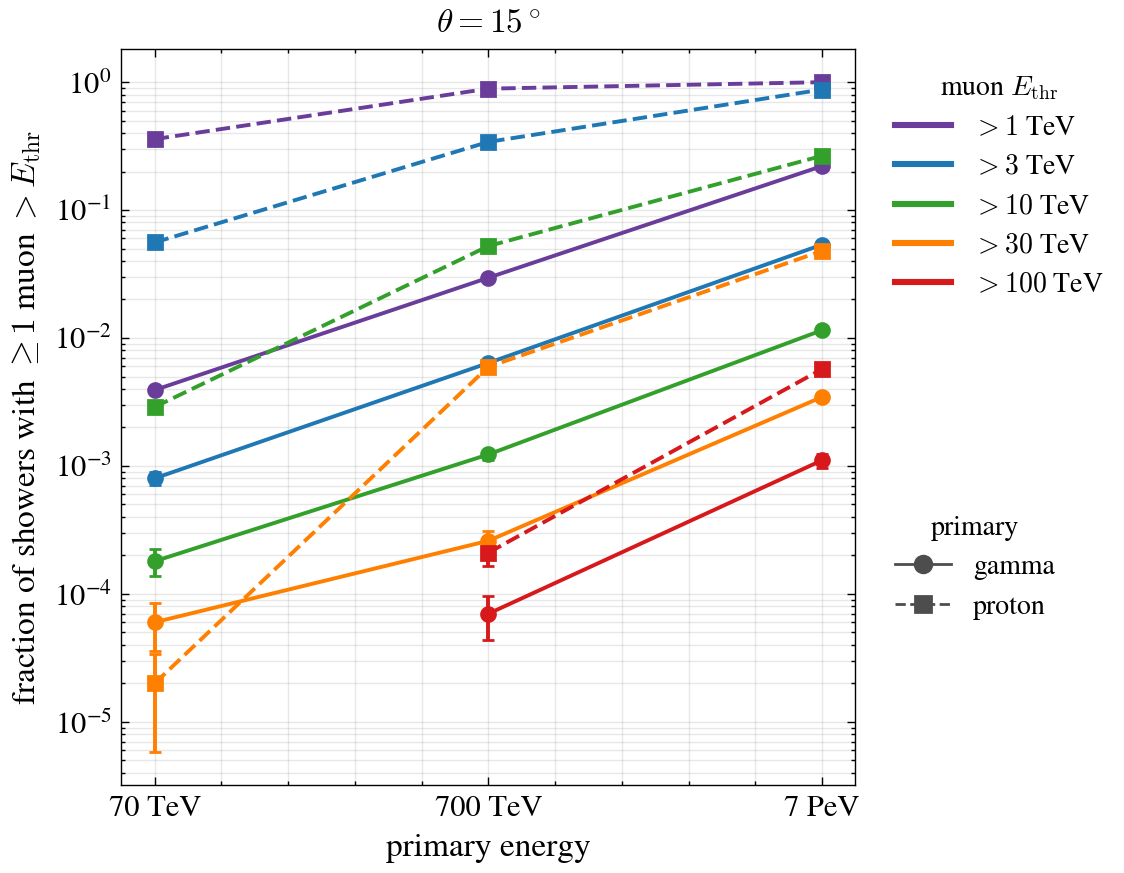}
     \caption{Fraction
 of showers containing at least one muon above the threshold $E_{\rm thr}=1,3,10,30,100~\mathrm{TeV}$ (color scale, cold to warm), as~a function of primary energy, for~gamma (solid, circles) and proton (dashed, squares) primaries at $\theta=15^{\circ}$; see Table~\ref{tab:corsika} for the number of showers of each~configuration.}\label{fig:muontail}
\end{figure}

Energetic muons are not rare in gamma showers at PeV energies. Figure~\ref{fig:muontail} shows the fraction of showers containing at least one muon above $E_{\mu}=1$--$100~\mathrm{TeV}$, from~the $\sim$$10^{5}$-shower fixed-energy production ($\ddagger$ in Table~\ref{tab:corsika}). For~gammas, the~fraction with a muon above $1~\mathrm{TeV}$ grows from $\sim$$0.4\%$ at $70~\mathrm{TeV}$ to $\sim$$22\%$ at $7~\mathrm{PeV}$, as~the photonuclear and muon-pair channels become more effective. Proton showers are far richer, with essentially all of them containing such a muon at $7~\mathrm{PeV}$, and~the two fractions stay separated by more than an order of magnitude above $10~\mathrm{TeV}$, where the proton curve is no longer saturated. These muon-rich gamma showers are the ones that a muon-based discriminator misclassifies; how their muons are distributed among showers is examined~next.

\unskip

\subsection{Clustering of the High-Energy~Muons}\label{clustering}

\begin{figure}[H]
  
\begin{adjustwidth}{-\extralength}{0cm}
   \centering
     \includegraphics[width=\linewidth]{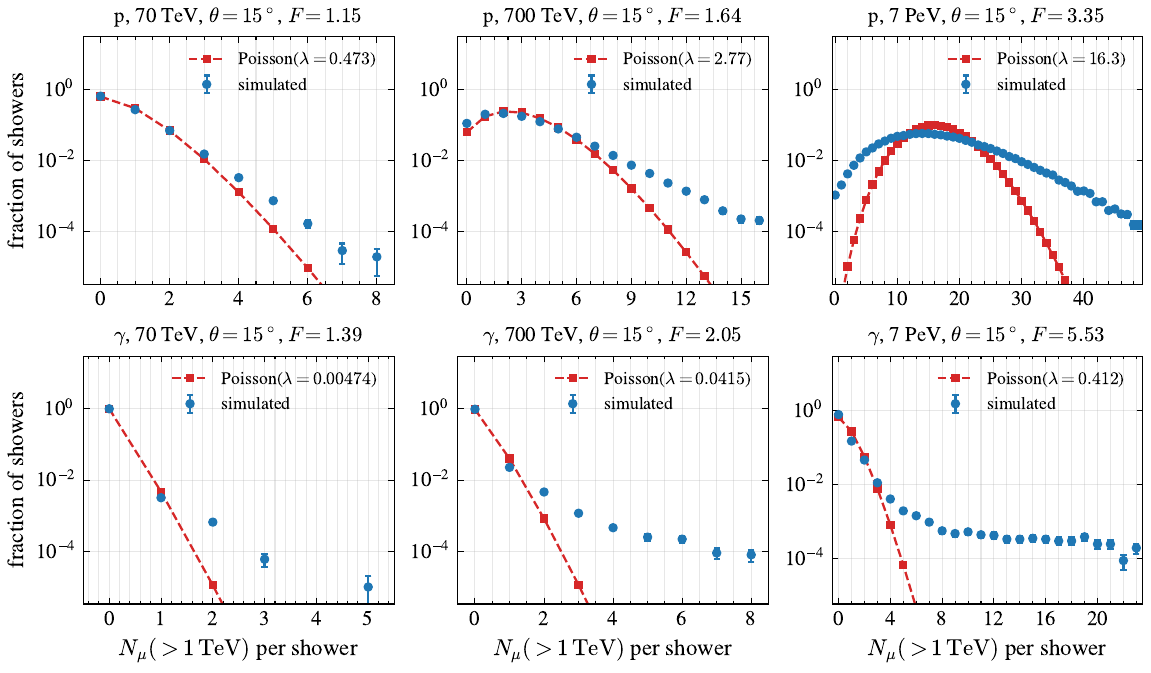}
\end{adjustwidth}
     \caption{Per-shower multiplicity of muons above $1~\mathrm{TeV}$ (blue
     circles) compared with a Poisson distribution of the same mean (red
     squares), for~proton- (\textbf{top row}) and gamma-induced (\textbf{bottom row}) showers at
     $\theta=15^{\circ}$; primary energy increases from left to right. $F$ is
     the Fano factor $\mathrm{var}(N_{\mu})/\langle N_{\mu}\rangle$, equal to
     unity for a Poisson process. The~horizontal axis is truncated at the
     $99.9$th percentile of each distribution; the full range extends to
     $N_{\mu}=41$ for gammas and $68$ for protons at $7~\mathrm{PeV}$.}
     \label{fig:multiplicity}
\end{figure}

Figure~\ref{fig:muontail} reports how often a shower contains \emph{at least one}
energetic muon, which by itself says nothing about how many it contains when it
does. The~distinction matters: were the energetic muons produced independently
of one another, the~per-shower multiplicity $N_{\mu}(>E_{\rm thr})$ would follow
a Poisson distribution of the measured mean, and~the single number of
Figure~\ref{fig:muontail} would carry all the information. Figure~\ref{fig:multiplicity}
shows that this is not the case for either~primary.

We quantify the departure with the Fano factor
$F=\mathrm{var}(N_{\mu})/\langle N_{\mu}\rangle$, which equals unity for a
Poisson process (Table~\ref{tab:fano}). Taking the $1~\mathrm{TeV}$ threshold, $F$
grows from $1.39$ at $70~\mathrm{TeV}$ to $5.53$ at $7~\mathrm{PeV}$ for gamma showers
and from $1.15$ to $3.35$ for proton showers: both primaries are overdispersed,
increasingly so with energy, and~the gamma showers more than the protons at
every energy. The~effect is sizeable. At~$7~\mathrm{PeV}$, gamma showers carry on average
$0.41$ muons above $1~\mathrm{TeV}$: if these muons were independent (Poisson),
$34\%$ of the showers would contain at least one, whereas the simulation finds
only $22\%$, because~the muons are concentrated in fewer showers, which then
contain about two~each.

The origin of this excess variance is not the same for the two primaries, and~the simulations allow the two cases to be separated. Conditioning on the height
$h_{1}$ of the first interaction, which is recorded for every shower, the~variance decomposes as $\mathrm{var}(N_{\mu}) = \langle\mathrm{var}(N_{\mu}|h_{1})\rangle
+ \mathrm{var}(\langle N_{\mu}|h_{1}\rangle)$; since a Poisson core would
contribute $\langle\mathrm{var}(N_{\mu}|h_{1})\rangle = \langle N_{\mu}\rangle$,
the ratio
\begin{equation}
f_{h} = \frac{\mathrm{var}(\langle N_{\mu}|h_{1}\rangle)}
             {\mathrm{var}(N_{\mu}) - \langle N_{\mu}\rangle}
\label{eq:fano_decomp}
\end{equation}
is the fraction of the non-Poisson variance for which the first interaction
alone accounts. We evaluate $\langle N_{\mu}|h_{1}\rangle$ in twenty quantile
bins of $h_{1}$, so that no functional form is assumed; halving the number of
bins changes $f_{h}$ by at most $0.03$.

For proton showers $f_{h}=0.70$, $0.49$ and $0.42$ at $70~\mathrm{TeV}$,
$700~\mathrm{TeV}$ and $7~\mathrm{PeV}$: between $40\%$ and $70\%$ of the non-Poisson scatter is simply the first interaction occurring at higher or lower levels in
the atmosphere. The~correlation has the expected sign and is strong, with the~mean
multiplicity at $7~\mathrm{PeV}$ rising from $9.1$ in the lowest decile of $h_{1}$
to $23.1$ in the highest, because~pions produced where the air is thinner decay
to muons instead of re-interacting. This is the same fluctuation that populates
the muon-poor proton tail of Figure~\ref{muoncontent}. For~gamma showers, in~contrast, $f_{h}$ does not exceed $0.003$ at any energy: where the
EM cascade begins carries essentially no information on how many
TeV muons it will eventually produce. That is what one expects if those muons
originate in a single, rare photonuclear interaction that may occur anywhere
along the cascade, largely independently of the first pair-production vertex,
and that yields a small hadronic sub-shower, hence yielding several energetic muons at
once, whenever it does occur. The~long, nearly flat tails of the gamma panels of Figure~\ref{fig:multiplicity} are the direct signature of this behavior: at $7~\mathrm{PeV}$, the Poisson expectation has fallen to $5\times10^{-6}$ by $N_{\mu}=6$, while the simulated distribution still holds $1.4\times10^{-3}$ there, and~at $70~\mathrm{TeV}$, the excess is already a factor $60$ at $N_{\mu}=2$.

This carries a practical consequence for gamma/hadron separation. The~muon-rich
gamma showers, precisely those that a muon-based discriminator misclassifies,
are substantially more frequent than what a Poisson description of the muon content
would suggest, so the residual overlap quantified in Section~\ref{discrimination}
cannot be estimated from the mean muon content alone. Their rate is moreover
governed by the photon--nucleus cross section, the~least constrained ingredient
of the simulation at these energies, which makes the multiplicity distribution
of Figure~\ref{fig:multiplicity} a more sensitive probe of that cross section than
the integral fractions of Figure~\ref{fig:muontail}.

\vspace{-6pt}

\begin{table}[H]
\caption{Mean per-shower multiplicity of muons above $1~\mathrm{TeV}$, its Fano
factor $F$, and~the fraction $f_{h}$ of the non-Poisson variance accounted for
by the height of the first interaction (Equation~(\ref{eq:fano_decomp})), at~$\theta=15^{\circ}$. Independent muon production would give $F=1$, for~which $f_{h}$ is undefined because the excess variance vanishes. The~first interaction explains a large part of the
proton excess and none of the gamma excess.}\label{tab:fano}
\begin{tabularx}{\textwidth}{Lccccccc}
\toprule
 & \multicolumn{3}{c}{\boldmath{$\gamma$}} & \multicolumn{3}{c}{\boldmath{$p$}} \\
\cmidrule{2-7}
 & \textbf{70 TeV} & \textbf{700 TeV} & \textbf{7 PeV} & \textbf{70 TeV} & \textbf{700 TeV} & \textbf{7 PeV} \\
\midrule
$\langle N_{\mu}(>1\,\mathrm{TeV})\rangle$ & $0.0047$ & $0.042$ & $0.41$ & $0.47$ & $2.77$ & $16.34$ \\
$F=\mathrm{var}/\mathrm{mean}$             & $1.39$   & $2.05$  & $5.53$ & $1.15$ & $1.64$ & $3.35$ \\
$f_{h}$                                    & $<$0.003 & $<$0.003 & $<$0.003 & $0.70$ & $0.49$ & $0.42$ \\
\bottomrule
\end{tabularx}
\end{table}

\section{Shower Distributions with Low~Sampling}\label{sampling}

In the context of EAS ground-based detection techniques, water-Cherenkov detector array (WCDA) stands out by means of shower footprint sampling at the ground level to reconstruct primary particle features: energy, direction, and~composition. Examples of this class of instruments are the currently operating HAWC (\url{https://www.hawc-observatory.org/}, accessed on 18 December 2026) and LHAASO, as well as the~future SWGO (\url{https://www.swgo.org/}, accessed on 18 December 2026), which are dedicated to gamma-ray astronomy; the second is the Pierre Auger Observatory (\url{https://www.auger.org/}, accessed on 18 December 2026),%
 dedicated to cosmic-ray observations. These arrays sample only a fraction of the shower footprint, which motivates re-evaluating the observables of the previous sections on a sampled footprint. In~their outer regions, the~fraction of the ground covered by detectors is typically about 5\%.

We therefore retain each muon, electron and photon of every event with a uniform probability of $0.05$ and recompute the lateral profiles of Figure~\ref{radialdensity15}. This random sampling does not reproduce a specific detector layout: a realistic treatment would place the detectors at defined positions, as~in the optimization of the SWGO array layout by~\citet{SWGOLO}, which is beyond the scope of this paper. Since the observables considered here (LDFs, muon content and the muon-to-EM ratio) are counting quantities, and~an array of thousands of detectors samples the footprint at many independent positions, random sampling provides a first-order approximation of a sparse, approximately uniform array, while keeping the study independent of any particular~configuration.

\begin{figure}[H]
   
\begin{adjustwidth}{-\extralength}{0cm}
  \centering
     \includegraphics[width=1\linewidth]{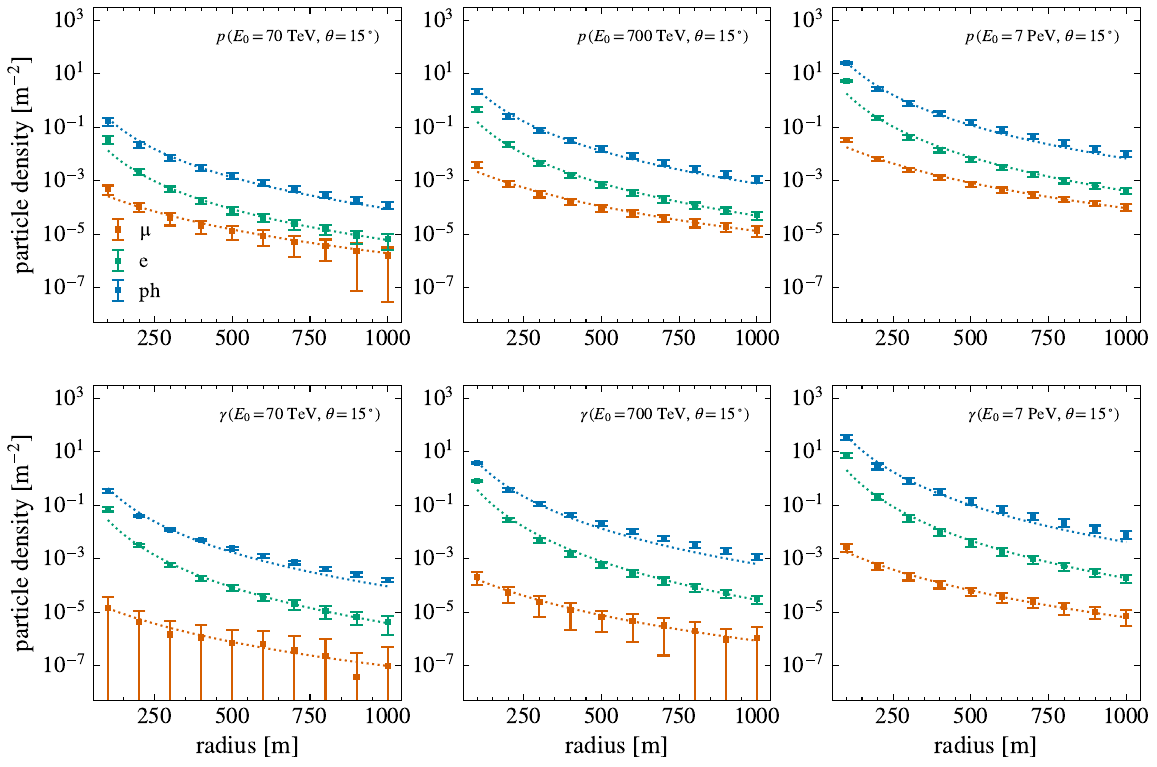}
\end{adjustwidth}
     \caption{Muon,
 electron and photon density as functions of the radius assuming a sampling of 5\% of the shower footprint for 100 proton and 100 gamma showers with an inclination of $\theta=15~^{\circ}$. The~dotted lines show the fits of Equation~(\ref{eq:ldf}) from Figure~\ref{radialdensity15} rescaled by the sampling fraction $0.05$, i.e.,~with the same shape parameters ($p_1$, $p_2$, $R$) and only the normalization $p_0$ reduced.}\label{particle_density_FF5}
\end{figure}

\begin{figure}[H]
     \includegraphics[width=0.75\linewidth]{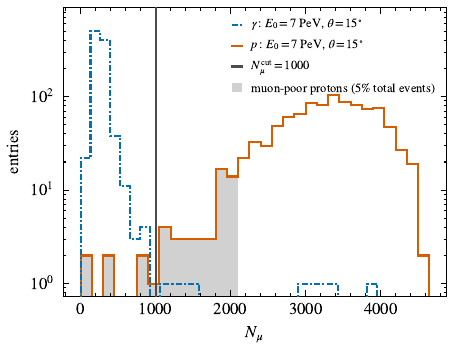}
     \caption{Muon content at ground level for a $5\%$ shower sampling of 1000 gamma- and 1000 proton-initiated EAS with primary energy $E_{0}=7~\mathrm{PeV}$ and zenith angle $\theta=15~^{\circ}$. The~average number of muons for proton events is $\langle N_{\mu}^{p}\rangle=3247$, and $\langle N_{\mu}^{\gamma}\rangle=290$~for gamma showers. In~gray bars, the~muon-poor proton events are defined as the $5\%$ of proton showers with the lowest muon~content.}\label{muoncontent_FF005}
\end{figure}

Figure~\ref{particle_density_FF5} shows the resulting muon, electron and photon density as a function of radius at the ground using the 5\% of the shower footprint. The~particle densities obtained from the shower sampling exhibit approximately one order of magnitude less than the values shown in Figure~\ref{radialdensity15}. However, the~distribution shape and the particle densities hierarchy (larger densities for photons, lower densities for muons) are conserved. This is expected, since a random thinning of the footprint acts as a uniform rescaling of the lateral density and preserves its radial shape: the same LDF fits of Equation~(\ref{eq:ldf}) obtained from the full footprint (Figure~\ref{radialdensity15}), with~unchanged shape parameters ($p_1$, $p_2$, $R$) and only the normalization $p_0$ scaled by the sampling fraction, describe the sampled profiles well (dotted lines in Figure~\ref{particle_density_FF5}). In~addition, we reevaluated the muon distribution for 1000 gamma- and proton-induced showers of primary energy $E_{0}=7~\mathrm{PeV}$ and $\theta=15~^{\circ}$ with a sampling $5\%$. From~Figure~\ref{muoncontent_FF005}, it can be observed that the average number of muons for gammas and protons decreased by $95\%$ compared to the average values reported in Figure~\ref{muoncontent}, as~expected. In~addition, using a cut $N_{\mu}^{\text{cut}}=1000$, no change in the ratio of a false primary to a true primary was~observed.

\unskip

\section{Primaries~Discrimination}\label{discrimination}\label{EM2muonration}

At PeV energies, the~CR background exceeds the gamma-ray signal by several orders of magnitude ($\sim$$10^{4}$--$10^{6}$), requiring highly efficient gamma/hadron discrimination algorithms. Because~hadronic showers are far richer in muons than EM ones, most discriminators exploit the muon content, an~idea dating back to~\citet{mazezawadzki}, either directly through the number of muons at the ground level~\citep{LHAASO_12sources_PeV_2021} or through the muon-to-EM ratio adopted, {e.g}., by~LHAASO-KM2A in the form $R=\log_{10}(N_{\mu}/N_{e})$~\citep{KM2Aperformance}. Complementary handles include the arrival-time distribution of the shower front~\citep{arrivaltime} and the topology of the footprint, such as its compactness, introduced by~\mbox{\citet{HAWCcompactness}}, or~smoothness, which now also underpin machine-learning discriminators operating directly on the ground pattern (\citet{Pirke2026};~\citet{footprintML}). A~further, powerful approach, proposed by~\citet{azimuthruben}, exploits the azimuthal fluctuations of the particle distribution at the ground level: hadronic sub-showers break the azimuthal symmetry of the muon footprint, whereas gamma showers remain nearly isotropic. This idea has been developed by~\citet{LCmPeV} into the $LC_{m}$ estimator, a~measure of the azimuthal non-uniformity of the muon footprint, and is~shown to reach the proton rejection factor $R_{p}$ of order $10^{4}$ at PeV energies, specifically for the rare muon-poor proton showers that most closely mimic gammas, using dedicated simulations of $\sim$$10^{6}$ events, and~generalized to realistic arrays with finite fill factor by~\citet{LCmarrays}. 

Exploiting the muon content in practice requires a detector that is able to tag muons against the overwhelming EM signal, for~example, the dedicated, soil-shielded underground water-Cherenkov muon detectors of LHAASO-KM2A~\citep{KM2Aperformance}, or~the depth and timing of the water-Cherenkov tanks of HAWC, in~which penetrating muons leave a large, prompt signal~\citep{HAWCmuon}. Muon identification is nevertheless imperfect, so the achievable gamma/hadron separation efficiency is always below~unity. 

In this work, we focus on the muon-to-EM density ratio as a gamma/hadron discriminator, characterize its behavior across the TeV--PeV range, and~assess its robustness under a realistic $5\%$ sampling of the footprint (Section~\ref{sampling}).

\begin{figure}[H]
     \includegraphics[width=0.75\linewidth]{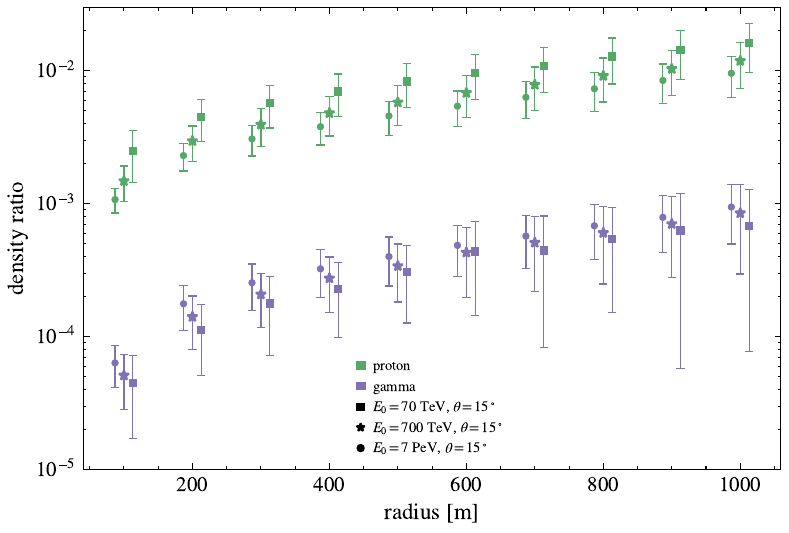}
     \caption{Ratio
 of muon density to EM particle density (electron plus photon density) for $100$ gamma- (purple) and $100$ proton-induced (green) showers with energy $E_{0}=[70~\mathrm{TeV}, 700~\mathrm{TeV}, 7~\mathrm{PeV}]$ and zenith angle $\theta=15~^{\circ}$.}\label{densityratio}
\end{figure}

Proton showers produce approximately one order of magnitude more muons than gamma showers at a given energy (see Figure~\ref{muoncontent}). This difference can be exploited to build a gamma/hadron discriminator at the detector level by computing the ratio of muon density to EM particle density (electron plus photon density). This ratio can be observed in Figure~\ref{densityratio}, where by using the muon and EM particle densities calculated in Section~\ref{radialdensity}, we achieve a clear separation between gamma and proton events over the two decades in primary energy considered. We observe that the ratio is larger for low-energy protons ($E_{0}=70~\mathrm{TeV}$) and~for the higher-energy gammas ($E_{0}=7~\mathrm{PeV}$). In~the case of proton showers, this behavior can be explained by the fact that the number of muons scales as $\propto$$E_{0}^{\beta}$ with $\beta<1$. Therefore, although~the number of muons increases with primary energy, the~muon production rate grows sublinearly. In~the case of gamma showers, a~higher ratio for the most energetic events is given by the increasing probability of muon production through photonuclear interactions such as pion photoproduction and muon--antimuon pair production. It is worth mentioning that the separation by means of this ratio is preserved for cascades with $\theta=35^{\circ}$, as shown in Figure~\ref{densityratio35}. Because~the ratio depends on primary energy, in~a real measurement, where the energy is reconstructed rather than known a priori, the~residual overlap between high-energy gamma and low-energy proton showers should be assessed over the actual energy~spectrum.

\begin{figure}[H]
     \includegraphics[width=.75\linewidth]{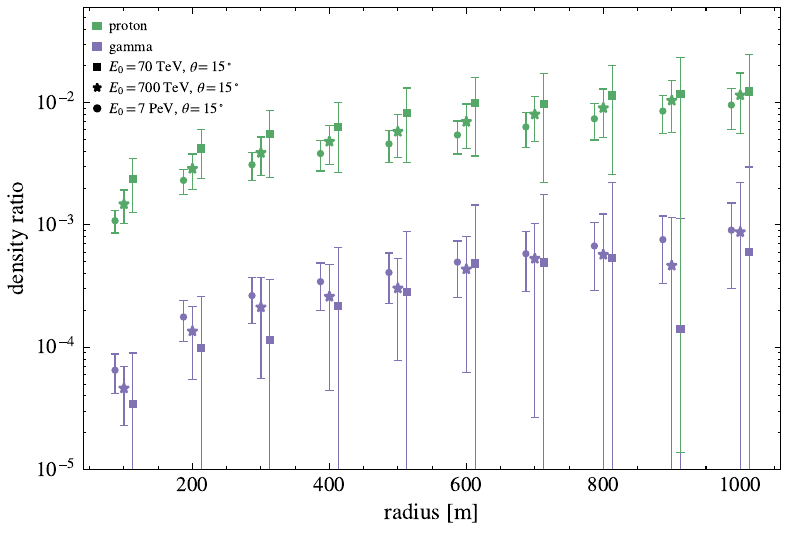}
     \caption{Ratio of muon density to EM particle density using a shower sampling equal to 5\% for~$100$ gamma- (purple) and $100$ proton-induced (green) showers, with energy $E_{0}=[70~\mathrm{TeV}, 700~\mathrm{TeV}, 7~\mathrm{PeV}]$ and zenith angle $\theta=15~^{\circ}$. The~uncertainties at the outer radii become larger due to the low number of~muons.}\label{densityratioFF5}
\end{figure}

Because WCDAs are not capable of detecting all muons produced in an event, we also evaluated the performance of the gamma/hadron discriminator shown in Figure~\ref{densityratio} using the $5\%$ shower sampling. Figure~\ref{densityratioFF5} shows the discriminator based on the ratio of the muon density to the EM particle density, using the sampled lateral profiles shown in Figure~\ref{particle_density_FF5}. We observe that the separation between the gamma and proton showers is preserved, as~well as the~energy dependence of the ratio: lower-energy proton showers and higher-energy gamma showers exhibit larger density~ratios.

To quantify the separation power of the muon-to-EM ratio, we cast it as a per-event gamma/hadron classifier and build the corresponding ROC curve. For~each primary energy we compute, within~the analysis radius $r=1000~\mathrm{m}$, the~discriminant $D$ of every shower, either the muon-to-EM ratio $N_{\mu}/N_{\rm EM}$ or the muon number $N_{\mu}$ alone, and~scan a threshold $\xi$ on it, tagging an event as a gamma when $D<\xi$. Denoting by $N_{\gamma}(D<\xi)$ and $N_{p}(D<\xi)$, the numbers of gamma and proton showers passing this cut, out of $N_{\gamma}^{\rm tot}$ and $N_{p}^{\rm tot}$ simulated, the~gamma efficiency, proton survival, proton rejection and quality factor read
\begin{equation}
\varepsilon_{\gamma}(\xi)=\frac{N_{\gamma}(D<\xi)}{N_{\gamma}^{\rm tot}},\qquad
\varepsilon_{p}(\xi)=\frac{N_{p}(D<\xi)}{N_{p}^{\rm tot}},\qquad
R_{p}=\frac{1}{\varepsilon_{p}},\qquad
Q=\frac{\varepsilon_{\gamma}}{\sqrt{\varepsilon_{p}}}.
\label{eq:roc}
\end{equation}
The
 ROC curve is computed as the cut $\xi$ is~varied.

Figure~\ref{fig:roc} shows the ROC at $\theta=15^{\circ}$, obtained from the $\sim$$10^{5}$-shower fixed-energy production ($\ddagger$ in Table~\ref{tab:corsika}). The~muon-to-EM ratio (solid curves) separates the two primaries almost completely: at a gamma efficiency $\varepsilon_{\gamma}=0.9$, it reaches a proton rejection $R_{p}\gtrsim5\times10^{4}$, at~least the level of the $LC_{m}$ estimator ($R_{p}\sim10^{4}$, see the beginning of this section). The~muon number $N_{\mu}$ alone (dotted curves) provides a fully resolved $R_{p}\simeq1.5\times10^{3}$. As~expected for an energy-normalized observable, the~fully resolved $N_{\mu}$ rejection is nearly independent of primary energy, $R_{p}\simeq1.4$--$1.7\times10^{3}$ from $70~\mathrm{TeV}$ to $7~\mathrm{PeV}$; for the ratio, whose rejection is a statistics-limited lower limit at every energy, the~bound grows from $\gtrsim$$5\times10^{4}$ at $70~\mathrm{TeV}$ to $\gtrsim$$1\times10^{5}$ at $7~\mathrm{PeV}$ (Table~\ref{tab:roc}). Under~the realistic $5\%$ footprint sampling, the separation degrades by less than one order of magnitude, still reaching $R_{p}\sim7\times10^{3}$ at $70~\mathrm{TeV}$ and $\gtrsim$$5\times10^{4}$ at $7~\mathrm{PeV}$.

We stress that this ROC assumes perfect muon identification and a primary energy known a priori, and~therefore represents an optimistic, mono-energetic bound. In~a real measurement, the reconstructed-energy spread mixes high-energy gammas with low-energy protons, the~residual overlap noted above, and~the finite muon-tagging efficiency of the detector further reduces $R_{p}$; moreover, as~for the muon-content numbers of Section~\ref{muonstarved}, the~absolute rejection carries a systematic uncertainty from the hadronic interaction model, while the order-of-magnitude separation is~robust.

\begin{figure}[H]
     \includegraphics[width=0.75\linewidth]{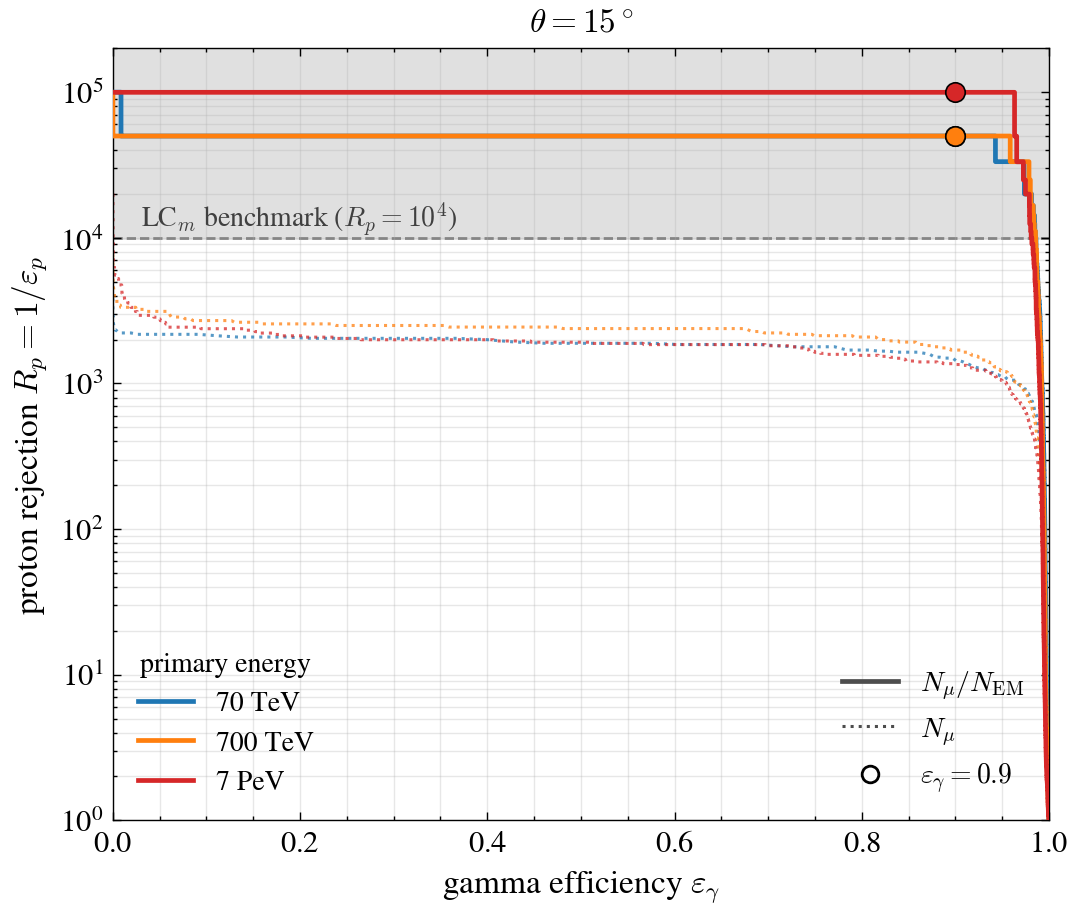}
     \caption{Proton rejection $R_{p}=1/\varepsilon_{p}$ versus gamma efficiency $\varepsilon_{\gamma}$ for the muon-to-EM ratio (solid) and the muon number $N_{\mu}$ (dotted) discriminants, at~$\theta=15^{\circ}$ and primary energies $70~\mathrm{TeV}$ (blue), $700~\mathrm{TeV}$ (orange) and $7~\mathrm{PeV}$ (red), corresponding to the subset $\ddagger$ in Table~\ref{tab:corsika}. Circles mark the $\varepsilon_{\gamma}=0.9$ working point. The~gray band ($R_{p}>10^{4}$) is statistics-limited, with fewer than ten protons surviving, so the ratio curve there is a lower limit; the dashed line is the $LC_{m}$ benchmark.}\label{fig:roc}
\end{figure}
\unskip

\begin{table}[H]
\caption{Gamma/hadron separation of the muon-based discriminators at $\theta=15^{\circ}$ for~the three fixed primary energies. $R_{p}$ is the proton rejection at $90\%$ gamma efficiency and $Q_{\max}$ is the maximum quality factor; ``$\gtrsim$'' denotes a statistics-limited lower limit, i.e.,~fewer than ten proton showers survive the cut. The~$5\%$ entries come from a single Poisson-sampling realization and carry a corresponding realization spread of order $10\%$ on $Q_{\max}$.}\label{tab:roc}

\begin{adjustwidth}{-\extralength}{0cm}
		\begin{tabularx}{\fulllength}{llcCccCc}
\toprule
 & & \multicolumn{3}{c}{\textbf{\boldmath{$R_{p}$ at $\varepsilon_{\gamma}=0.9$}}} & \multicolumn{3}{c}{\textbf{$Q_{\max}$}} \\
\cmidrule{3-8}
\textbf{Discriminant} & \textbf{Footprint} & \textbf{70 TeV} & \textbf{700 TeV} & \textbf{7 PeV} & \textbf{70 TeV} & \textbf{700 TeV} & \textbf{7 PeV} \\
\midrule
$N_{\mu}$            & full   & $1.4\times10^{3}$      & $1.7\times10^{3}$      & $1.4\times10^{3}$      & $35$          & $38$          & $33$ \\
$N_{\mu}/N_{\rm EM}$ & full   & $\gtrsim$$5\times10^{4}$ & $\gtrsim$$5\times10^{4}$ & $\gtrsim$$1\times10^{5}$ & $\gtrsim$$210$  & $\gtrsim$$215$  & $\gtrsim$$305$ \\
$N_{\mu}/N_{\rm EM}$ & $5\%$  & $6.7\times10^{3}$      & $\gtrsim$$2\times10^{4}$ & $\gtrsim$$5\times10^{4}$ & $76$          & $\gtrsim$$135$  & $\gtrsim$$215$ \\
\bottomrule
\end{tabularx}
\end{adjustwidth}
\end{table}

\section{Discussion and~Conclusions}\label{conclusions}

In this work, we used MC simulations generated by the state-of-the-art EAS generator \texttt{CORSIKA} v7.4100 to~analyze the properties of gamma- and proton-induced showers in the energy range $70~\mathrm{TeV}$ to $7~\mathrm{PeV}$ and inclinations $\theta=[15^\circ,35^\circ]$. In~particular, we drew from the energy and spatial distribution of muons, electrons and photons at the ground level, at~an altitude of $4770~\mathrm{m\,a.s.l}$.   
The patterns formed by these secondary particles on the ground are isotropically distributed when the inclination of the primary particle is $\theta=0$. However, this circular pattern gradually deforms into an elliptical shape as the inclination increases, being noticeably seen for angles >$35^{\circ}$. Although~gamma and proton showers exhibit similar contributions of EM particles, muons from proton events are approximately one order of magnitude higher than those from gamma events. The~muon content deposited at the ground level can be exploited as a key parameter to distinguish hadronic from EM cascade developments characterizing their lateral profiles. Consequently, starting from a simple calculation such as the radial particle density, an~ideal gamma/hadron discriminator is explored based on the ratio of the muon density to the EM particles density. These results confirm that the number of muons is a priori an~effective parameter for discriminating the gamma or hadron nature of the primary particle in the TeV-to-few-PeV energy range. Furthermore, we observed that primary discrimination based on this ratio is preserved even for events with inclinations $\theta=35^{\circ}$, as can be seen in Figure~\ref{densityratio35} given the similar values of their respective lateral distribution functions (LDFs; see Figure~\ref{radialdensity35}). Motivated by a typical fraction of the covered surface used in WCDAs, we observed that the discrimination based on this ratio is also preserved, for~a sample of the shower footprint is equal to $5\%$. Cast as a per-event classifier, this ratio reaches a proton rejection $R_{p}\gtrsim10^{4}$ at $90\%$ gamma efficiency (Figure~\ref{fig:roc}), a~value limited by the available simulated statistics and largely retained under the $5\%$ sampling. A~complete assessment would nonetheless require the final detector layout, including the actual tank positions, together with the muon/EM separation performance and efficiency of the specific detector, which lie beyond the scope of the present generator-level~study.

In addition, the~azimuthal fluctuations of the muon distribution at the ground level constitute a complementary and powerful discriminator: dedicated high-statistics studies have shown that they can reach proton rejection factors $R_{p}$ of order $10^{4}$ at PeV energies for the muon-poor showers that most closely mimic gammas (\citet{LCmPeV}). A~detailed treatment of this observable is beyond the scope of the present~work.

We also quantified the high-energy muon tail of gamma-induced showers, finding that a few percent of them already contain a muon above $1~\mathrm{TeV}$ at $700~\mathrm{TeV}$, rising to about a fifth at $7~\mathrm{PeV}$ (Figure~\ref{fig:muontail}), a~rate set by the photon--nucleus interaction and thus a sensitive probe of it. These energetic muons are moreover not produced independently of one another: the per-shower multiplicity is overdispersed with respect to a Poisson distribution of the same mean, with the~Fano factor reaching $5.5$ for gammas and $3.3$ for protons at $7~\mathrm{PeV}$ (Figure~\ref{fig:multiplicity}). Conditioning on the height of the first interaction shows that the two primaries fluctuate for different reasons: it accounts for roughly half of the non-Poisson variance of proton showers, through the well-known dependence of the muon content on how early the cascade starts, but~for none of that of gamma showers, as~expected if their energetic muons originate in a single rare photonuclear interaction that delivers several of them at once. Muon-rich gamma showers are therefore more frequent than the mean muon content alone would imply, which directly affects the residual overlap discussed above. We finally emphasize the importance of studying the muon-rich gammas and muon-poor protons in the PeV energy regime, given their crucial role in validating the interaction models for p-air and $\gamma$-air, included in EAS simulation software such as \texttt{CORSIKA}, whose extrapolations to the TeV--PeV energy scale are based on hadronic models tested at particle colliders operating at much lower energies. In~this respect, the~absolute muon numbers reported in this work are subject to the well-known Muon Puzzle, the~deficit of muons in air-shower simulations relative to data~\citep{muonpuzzle}, which becomes more pronounced towards the highest~energies.

The results presented here describe the shower at the observation level, before~any detector response, and~are therefore intended as a common input for the design of ground-based particle arrays at high-altitude sites. Translating them into measurable quantities requires a dedicated simulation of the specific instrument and of its layout. Such studies, as well as~the development of reconstruction algorithms that exploit the observables discussed here, will be the subject of future work.
\vspace{+6pt}

\authorcontributions{
Conceptualization, M.D. and T.D.; methodology, M.D., T.D., L.R.V., T.G., R.L. and M.V.; software, C.A. and L.R.V.; formal analysis, L.R.V.; investigation, L.R.V., T.G., R.L. and M.V.; resources, C.A. and M.D.; data curation, C.A. and L.R.V.; writing---original draft preparation, L.R.V.; writing---review and editing, M.D. and L.R.V.; visualization, L.R.V. and T.G.; supervision, M.D. and T.D. All authors have read and agreed to the published version of the manuscript.
}

\funding{
L.R.V. acknowledges a Ph.D. fellowship from the University of Padova. The~numerical simulations were carried out on the INFN-CNAF computing infrastructure, using resources allocated by INFN to the SWGO experiment.
}

\dataavailability{
This work was made using data from a big dataset of MC simulations owned and managed by the group of High Energy Astroparticle Physics of University of Padova, and~it can be requested by contacting the corresponding authors. The~codes used to process data are public and available at \url{https://github.com/recabarrenluis/Ground-Level-Signatures-of-Gamma-and-Proton-induced-EASs-in-the-PeV} (accessed on 18 December 2026%
).
} 

\acknowledgments{The authors would like to acknowledge fruitful discussions with Andrea Chiavassa%
, regarding the muon content in PeV showers, as well as~with Andrea Negro regarding the processing of shower simulations, both from the University of Torino and~INFN-Torino.}

\conflictsofinterest{The authors declare no conflicts of interest.
} 

\abbreviations{Abbreviations}{%
The following abbreviations are used in this manuscript:\\

\vspace{-15pt}
\noindent
\begin{longtable}[l]{@{}p{1.9cm} p{11cm}}

CR & Cosmic ray\\
EAS & Extensive air shower\\
EM & Electromagnetic\\
IACT & Imaging atmospheric Cherenkov telescope\\
LDF & Lateral distribution function\\
MC & Monte Carlo\\
NKG & Nishimura--Kamata--Greisen\\
ROC & Receiver operating characteristic\\
UHE & Ultra-high energy\\
VHE & Very-high energy\\
WCDA & Water-Cherenkov detector array
\end{longtable}
}

\setcounter{secnumdepth}{3}

\appendixtitles{yes}
\appendixstart
\appendix
\section{Appendices}
\unskip
\subsection{Complementary Ground Patterns and Lateral~Profiles}\label{Apfootprints}
\begin{figure}[H]
   
\begin{adjustwidth}{-\extralength}{0cm}
 \centering
    \includegraphics[width=0.95\linewidth]{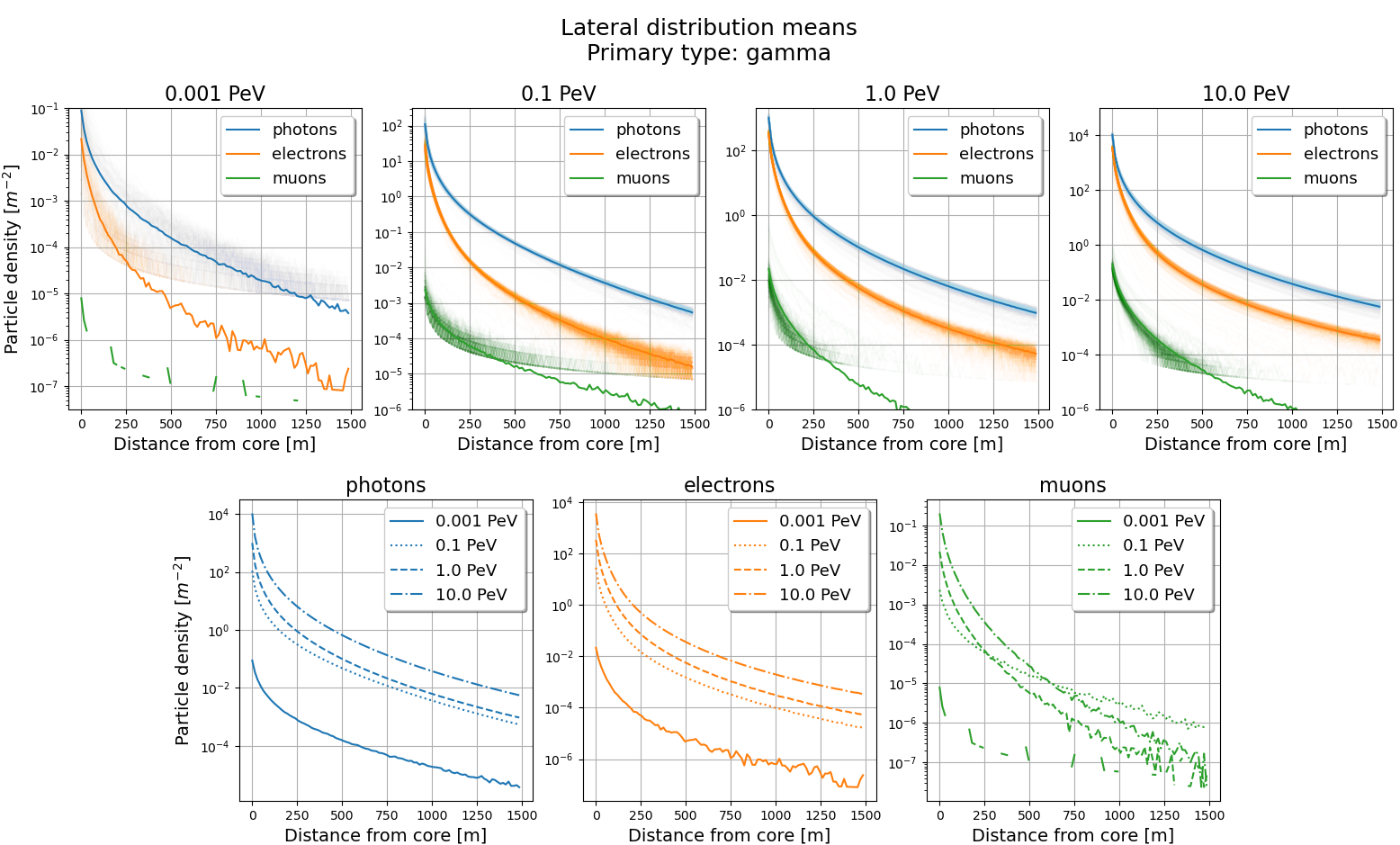}
\end{adjustwidth}
    \caption[Gamma-ray Lateral Distribution]{Mean
 lateral distribution for vertical showers initiated by gamma-rays with initial energy of 1 TeV, 100 TeV, 1 PeV and 10 PeV. Thin, light lines show the profiles of individual showers, illustrating their spread; thick lines show their mean.
}
    \label{lateral_distr_gamma}
\end{figure}

\begin{figure}[H]
  
\begin{adjustwidth}{-\extralength}{0cm}
  \centering
    \includegraphics[width=0.95\linewidth]{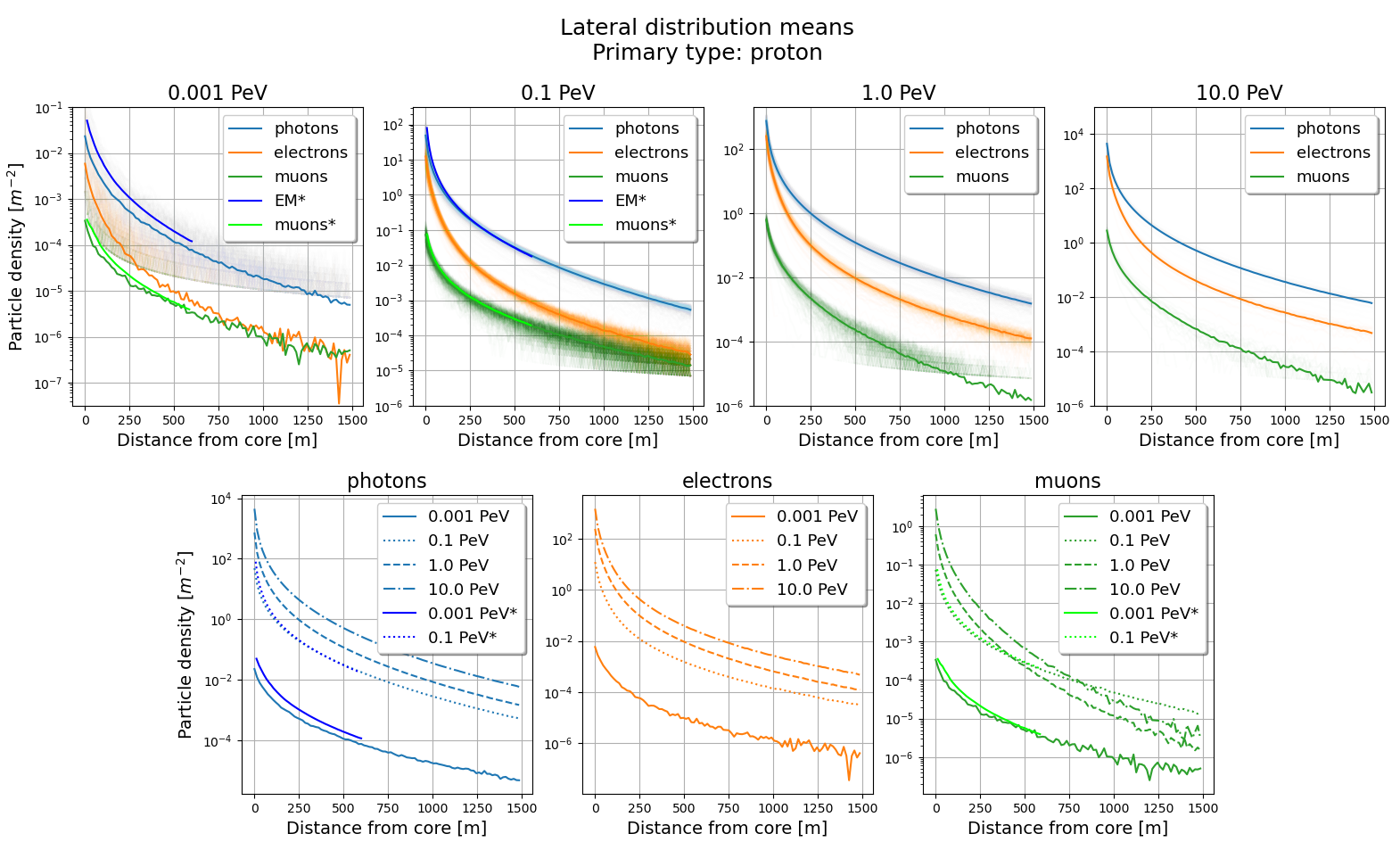}
\end{adjustwidth}
    \caption[Proton Lateral Distribution]{Mean
 lateral distribution for vertical showers initiated by protons with initial energy of 1 \nolinebreak TeV, 100 \nolinebreak TeV, 1 PeV and 10 PeV. Thin, light lines show the profiles of individual showers, illustrating their spread; thick lines show their mean. In~the legend, the~data marked with an asterisk are taken from~\cite{Parsons_2019}.}
    \label{lateral_distr_proton}
\end{figure}

 In order to complement this study, we added several gamma- and proton-initiated shower footprints corresponding to vertical events with primary energy in the TeV--PeV energy range. In~addition, in~Figures~\ref{lateral_distr_gamma}, and~\ref{lateral_distr_proton} we attach their respective lateral profiles. All these figures are taken from~\cite{Guercio2022}.

\begin{figure}[H]

   \subfloat{\includegraphics[scale=0.35]{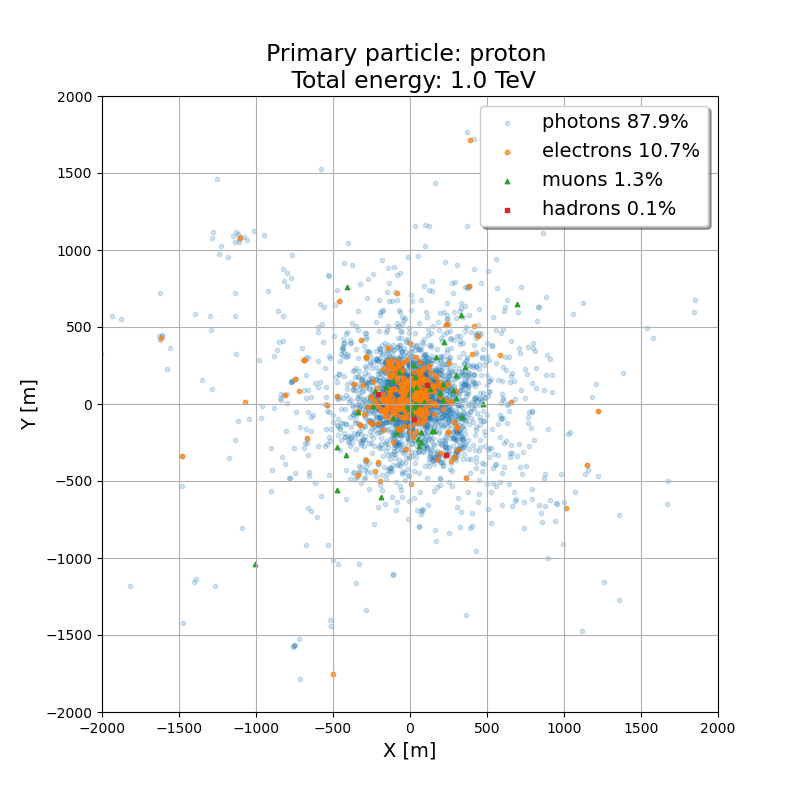}}
    \subfloat{\includegraphics[scale=0.35]{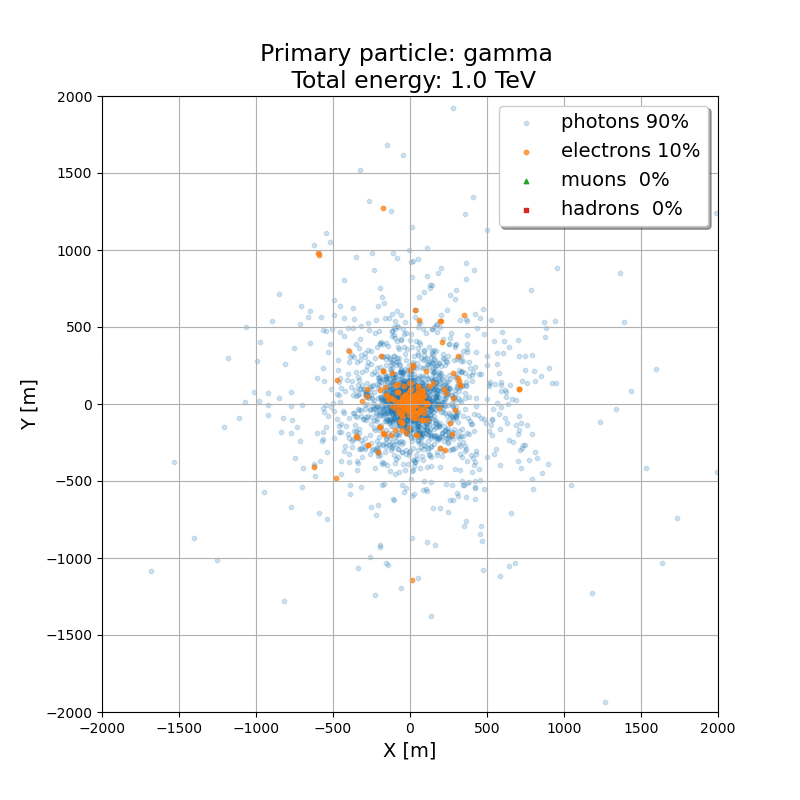}}\\
    \subfloat{\includegraphics[scale=0.35]{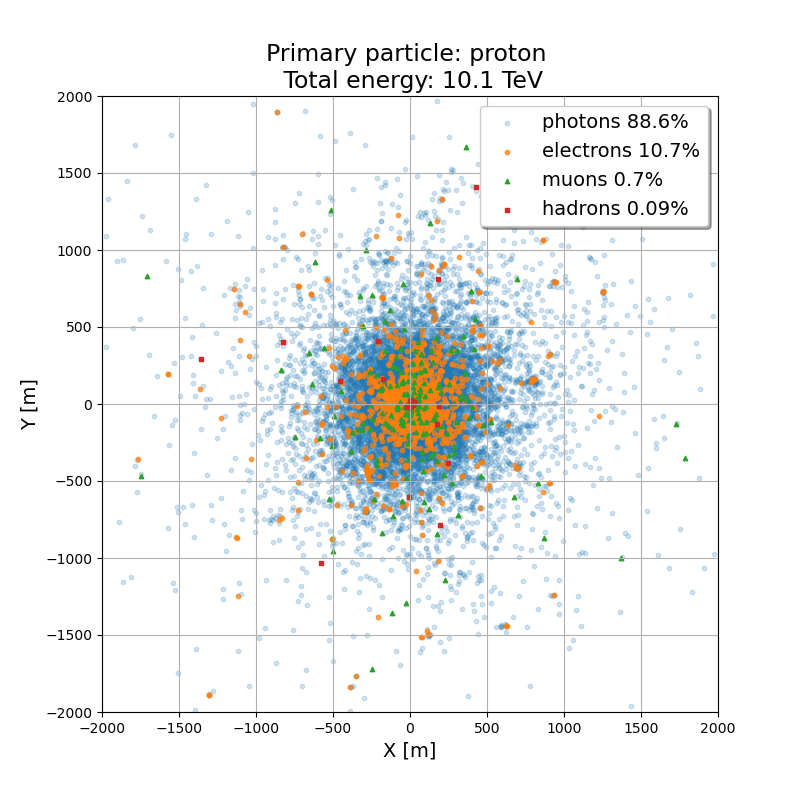}}
    \subfloat{\includegraphics[scale=0.35]{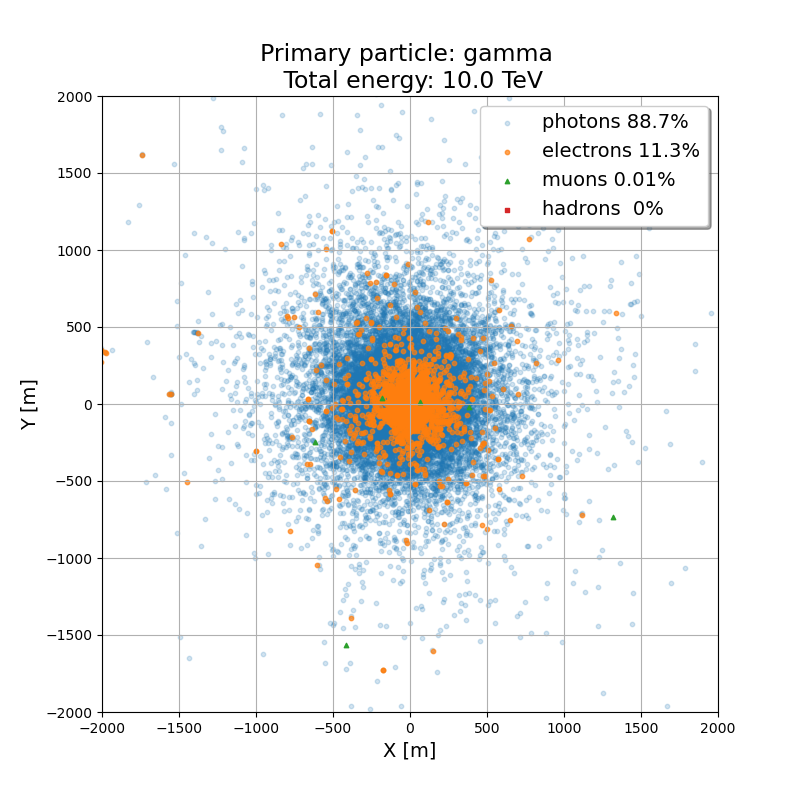}}
    
\caption{\textit{Cont.}}%
\end{figure}

\begin{figure}[H]\ContinuedFloat

    \subfloat{\includegraphics[scale=0.35]{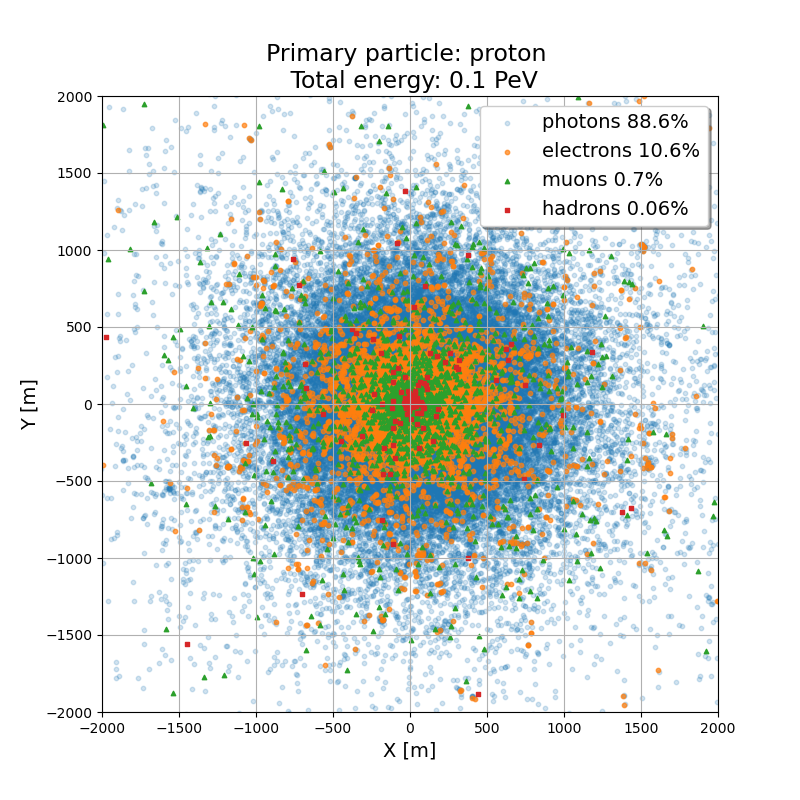}}
    \subfloat{\includegraphics[scale=0.35]{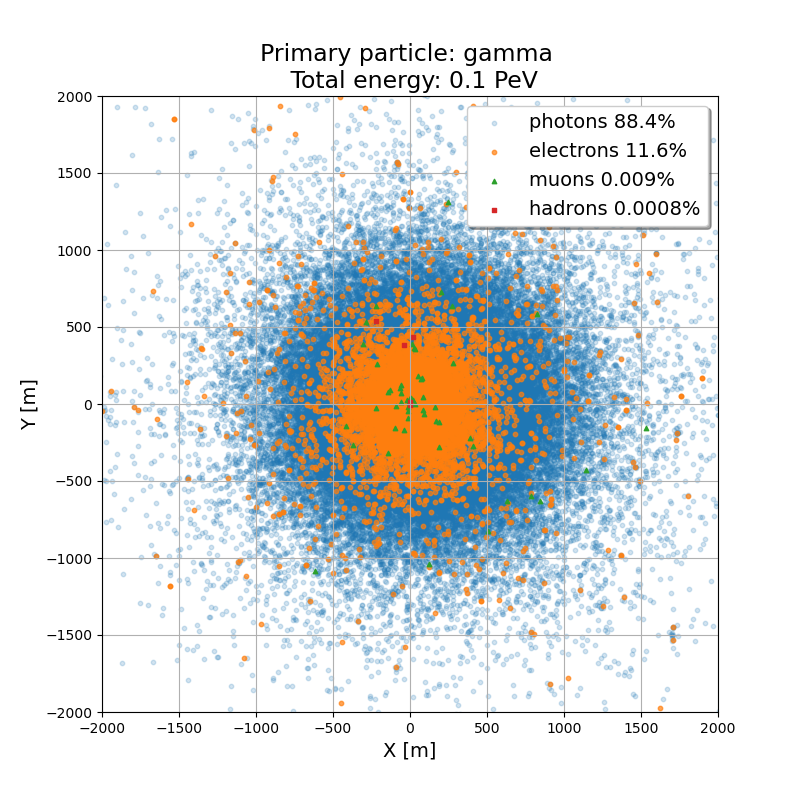}}\\
    \subfloat{\includegraphics[scale=0.35]{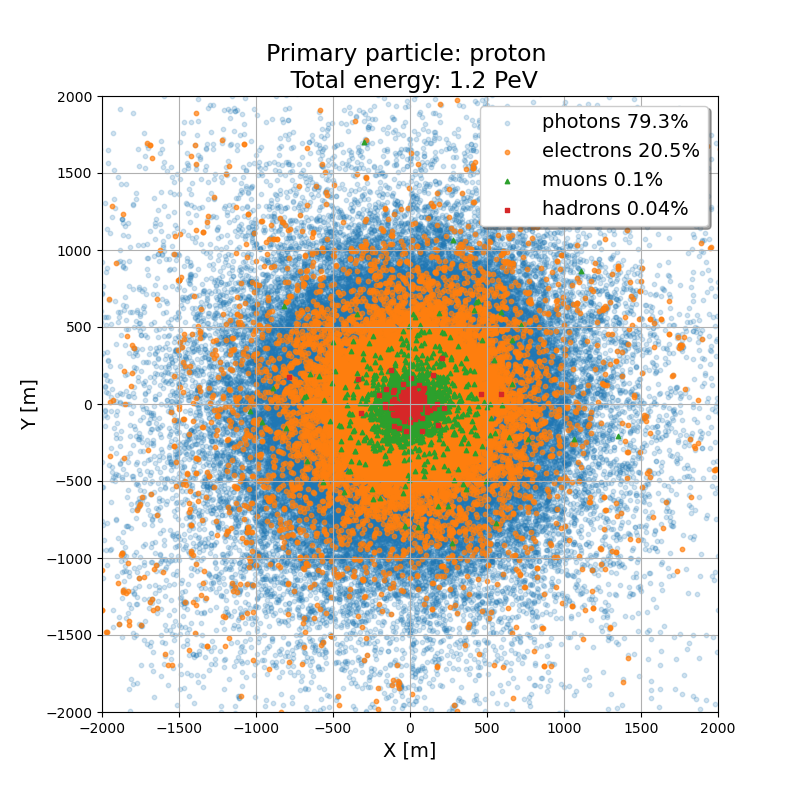}}
    \subfloat{\includegraphics[scale=0.35]{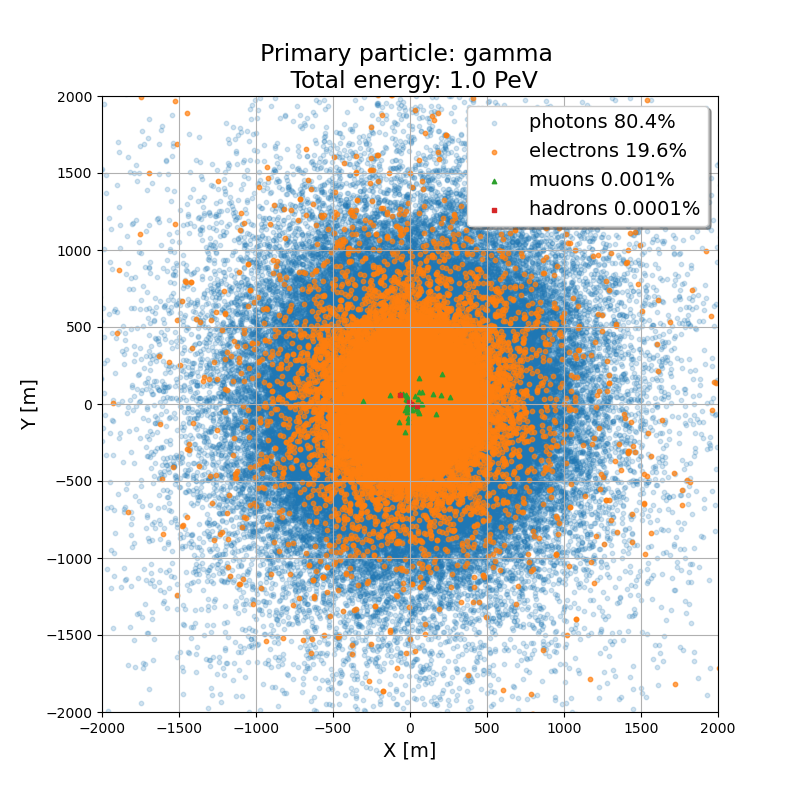}}\\

    \subfloat{\includegraphics[scale=0.35]{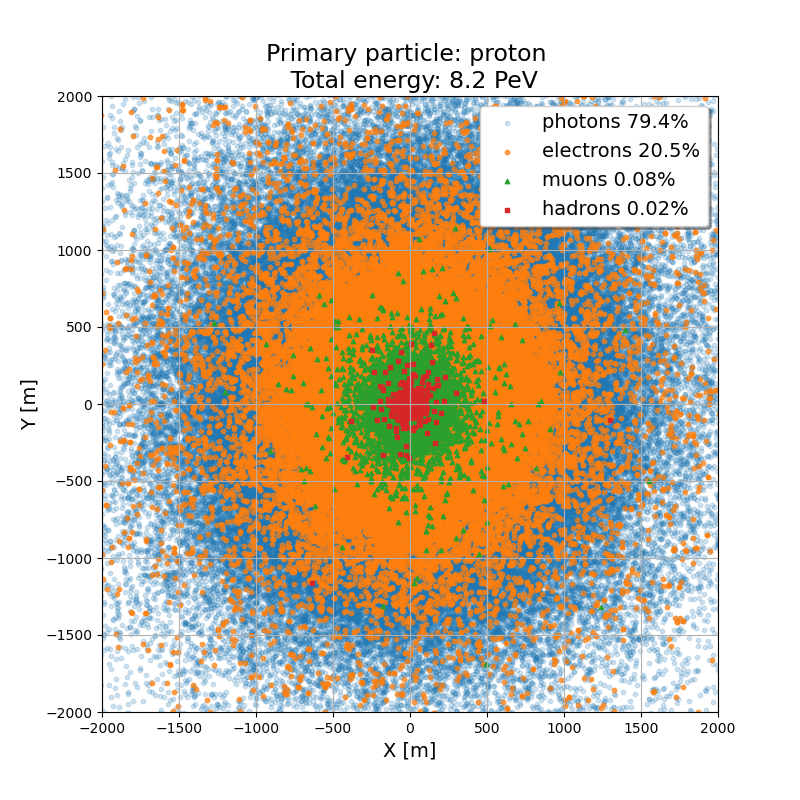}}
    \subfloat{\includegraphics[scale=0.35]{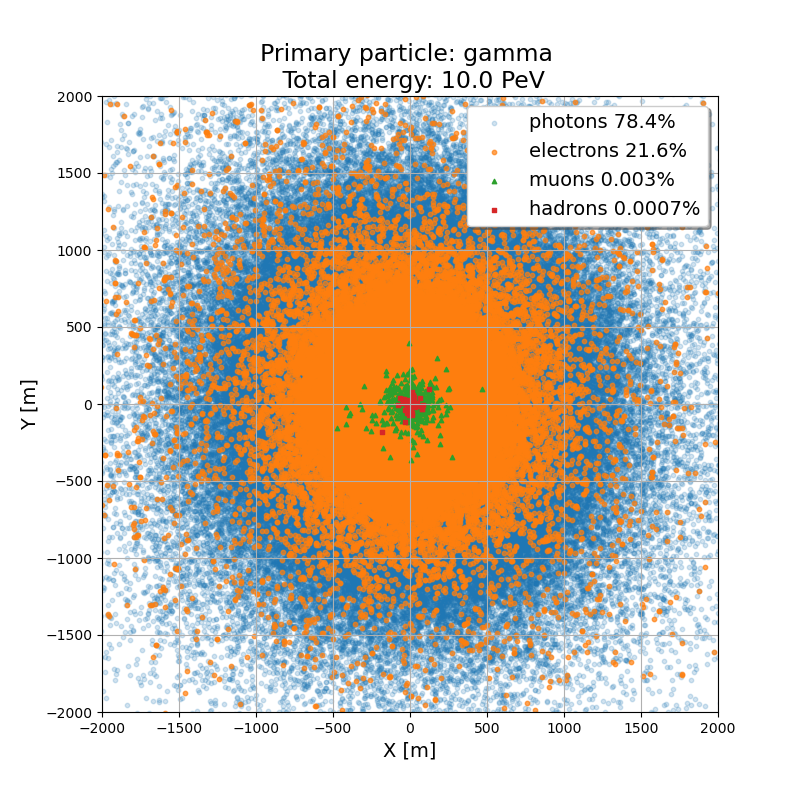}}
    \caption[Ground pattern]{Comparison
 of ground patterns of vertical gamma- and proton-induced EASs in the TeV-PeV energy range. In~the figure legends, muons, EM particles, and~hadrons contributions are shown.}
    \label{fig:ground_pattern}
\end{figure}
\unskip

\unskip

\subsection{Observables for Inclined Events $\theta=35^{\circ}$}\label{Apinclined}
The following figures show the observables computed in Sections~\ref{radialdensity},~\ref{muonstarved} and~\ref{EM2muonration} for events with $\theta=35^{\circ}$.
\begin{figure}[H]
     
     \includegraphics[width=\linewidth]{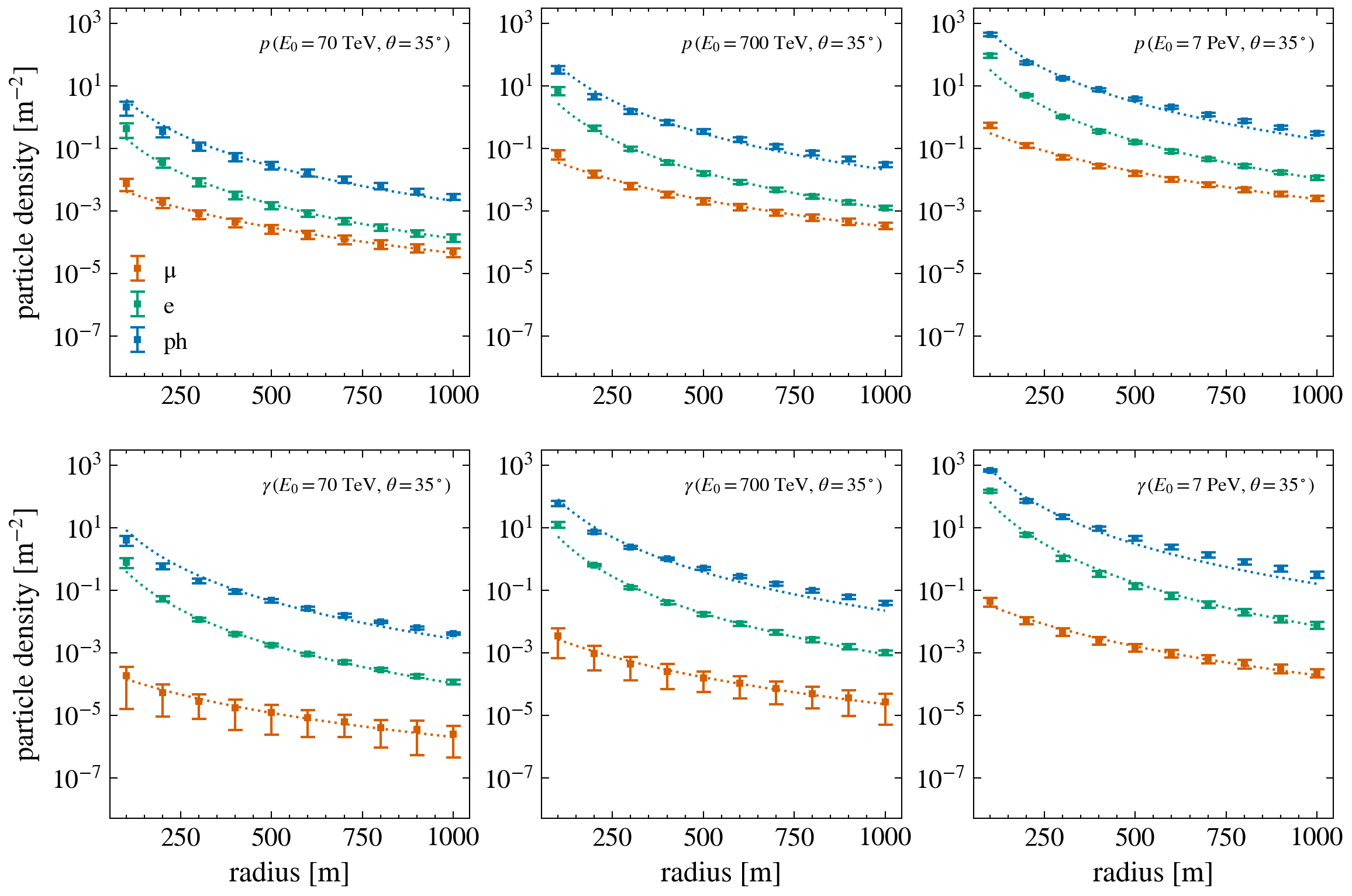}
     \caption{Particle radial density as function of the radius for $100$ proton- (\textbf{top row}) and $100$ gamma-induced (\textbf{bottom row}) showers with high inclination $\theta=35^{\circ}$. Primary energy increases from left to right: 70 TeV, 700 TeV, and~7 PeV. A~radial bin based on elliptical annuli of semi-minor axes 100 m in width was considered. The~dotted lines show the fit of Equation~(\ref{eq:ldf}).}\label{radialdensity35}
\end{figure}

\begin{figure}[H]
     \includegraphics[width=0.55\linewidth]{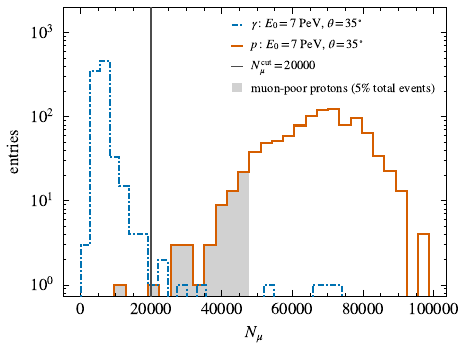}
     \caption{Muon
 content for 1000 gamma- and 1000 proton-initiated EASs with primary energy $E_{0}=7~\mathrm{PeV}$ and zenith angle $\theta=35~^{\circ}$. The~average number of muons in proton events is $\langle N_{\mu}^{p}\rangle=6.7\times 10^{4}$, consistent with $\langle N_{\mu}^{p}\rangle\propto E_{0}^{\beta}$, where $\beta<1$. For~gamma showers, the~average number of muons is $\langle N_{\mu}^{\gamma}\rangle=6.4\times10^{3}$. The~gray bars indicate the muon-poor proton events, defined as the $5\%$ of proton showers with the lowest muon~content.}\label{muoncontent35}
\end{figure}

Following the same procedure used in Section~\ref{muonstarved}, we computed the muon content for $1000$ events with inclination $\theta=35^{\circ}$, which is shown in Figure~\ref{muoncontent35}. We observe that the average number of muons is slightly higher compared to events with $\theta=15^{\circ}$. However, using $N_{\mu}^{\text{cut}}=2\times10^{4}$, the~ratio of a false gamma (orange entries) to a true gamma (blue entries) is $1\times10^{-3}$; meanwhile, the ratio of a false proton (blue entries) to a true proton (orange entries) corresponds to $9\times10^{-3}$.
\unskip

\begin{figure}[H]
     \includegraphics[width=0.85\linewidth]{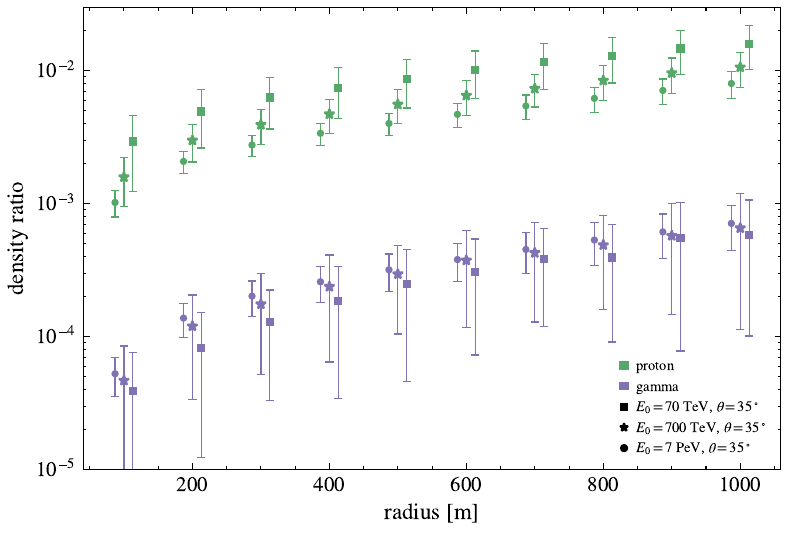}
     \caption{Ratio of muon density to EM particle density (electron plus photon density) for $100$ gamma- (purple) and $100$ proton-induced (green) showers with energy $E_{0}=[70~\mathrm{TeV}, 700~\mathrm{TeV}, 7~\mathrm{PeV}]$ and zenith angle $\theta=35~^{\circ}$.}\label{densityratio35}
\end{figure}

\subsection{Lateral Distribution~Fits}\label{Apldf}

This appendix collects the results of the LDF fits of Section~\ref{radialdensity}: the best-fit parameters of Equation~(\ref{eq:ldf}) in Table~\ref{tab:ldf_params}, as well as~the particle densities at reference radii and the local logarithmic slope derived from them in Table~\ref{tab:ldf_density}, for~$\theta=15^{\circ}$ (Figure~\ref{radialdensity15}) and $35^{\circ}$ (Figure~\ref{radialdensity35}).

\begin{table}[H]
\caption{Best-fit
 parameters of the lateral density distribution (Equation~(\ref{eq:ldf})) for muons, electrons and photons in gamma- and proton-induced showers at $\theta=15^{\circ}$ and $35^{\circ}$, with~the three primary energies arranged as columns for each parameter. The~scale radius $R$ and the cusp exponent $p_1$ are held fixed: $p_1=0$ for muons (Greisen form) and $p_1=1$ for the EM components ($e$, ph), the~NKG value for a shower age $s\simeq1$; only $p_0$ and $p_2$ are fitted. Uncertainties are from the fit~covariance.}\label{tab:ldf_params}
\begin{adjustwidth}{-\extralength}{0cm}
\footnotesize

		\begin{tabularx}{\fulllength}{l L c c ccc ccc}
\toprule
 & & & & \multicolumn{3}{c}{\textbf{\boldmath{$p_0$ [m$^{-2}$]}}} & \multicolumn{3}{c}{\boldmath{$p_2$}} \\
\cmidrule{5-10}
\textbf{Primary} & \textbf{Species} & \textbf{\boldmath{$R$} [m]} & \boldmath{$p_1$} & \textbf{70 TeV} & \textbf{700 TeV} & \textbf{7 PeV} & \textbf{70 TeV} & \textbf{700 TeV} & \textbf{7 PeV} \\
\midrule
\multicolumn{10}{c}{\textit{$\theta=15^{\circ}$}}\\
\midrule
\multirow{3}{*}{$\gamma$}
 & $\mu$      & 320 & $0$ & $(9.1\pm3.8)\times10^{-4}$  & $(1.18\pm0.33)\times10^{-2}$ & $0.13\pm0.02$              & $4.34\pm0.37$ & $4.61\pm0.22$ & $4.91\pm0.13$ \\
 & $e$        & 120 & $1$ & $5.4\pm0.9$                 & $92\pm13$                    & $(4.7\pm1.0)\times10^{2}$ & $4.04\pm0.09$ & $4.41\pm0.07$ & $4.31\pm0.09$ \\
 & $\mathrm{ph}$   & 120 & $1$ & $72\pm6$                    & $(7.8\pm0.7)\times10^{2}$    & $(8.4\pm1.3)\times10^{3}$ & $3.78\pm0.04$ & $3.99\pm0.04$ & $4.21\pm0.06$ \\
\cmidrule(lr){1-10}
\multirow{3}{*}{$p$}
 & $\mu$      & 320 & $0$ & $(1.68\pm0.32)\times10^{-2}$& $0.14\pm0.02$                & $1.24\pm0.15$             & $4.28\pm0.14$ & $4.45\pm0.10$ & $4.58\pm0.08$ \\
 & $e$        & 120 & $1$ & $1.7\pm0.4$                 & $23\pm4$                     & $(2.9\pm0.4)\times10^{2}$ & $3.32\pm0.10$ & $3.55\pm0.08$ & $3.74\pm0.06$ \\
 & $\mathrm{ph}$   & 120 & $1$ & $28\pm5$                    & $(3.8\pm0.5)\times10^{2}$    & $(4.2\pm0.4)\times10^{3}$ & $3.37\pm0.06$ & $3.57\pm0.06$ & $3.69\pm0.05$ \\
\midrule
\multicolumn{10}{c}{\textit{$\theta=35^{\circ}$}}\\
\midrule
\multirow{3}{*}{$\gamma$}
 & $\mu$      & 320 & $0$ & $(3.96\pm1.99)\times10^{-4}$& $(8.3\pm3.5)\times10^{-3}$   & $0.11\pm0.02$             & $3.73\pm0.38$ & $4.17\pm0.29$ & $4.48\pm0.11$ \\
 & $e$        & 120 & $1$ & $3.0\pm0.4$                 & $47\pm5$                     & $(7.1\pm0.8)\times10^{2}$ & $3.65\pm0.07$ & $3.91\pm0.05$ & $4.20\pm0.05$ \\
 & $\mathrm{ph}$   & 120 & $1$ & $59\pm5$                    & $(6.1\pm0.5)\times10^{2}$    & $(6.3\pm0.5)\times10^{3}$ & $3.51\pm0.04$ & $3.63\pm0.04$ & $3.79\pm0.04$ \\
\cmidrule(lr){1-10}
\multirow{3}{*}{$p$}
 & $\mu$      & 320 & $0$ & $(1.19\pm0.25)\times10^{-2}$& $0.11\pm0.02$                & $0.96\pm0.10$             & $3.94\pm0.14$ & $4.12\pm0.09$ & $4.24\pm0.07$ \\
 & $e$        & 120 & $1$ & $1.1\pm0.3$                 & $17\pm2$                     & $(2.3\pm0.2)\times10^{2}$ & $3.12\pm0.11$ & $3.34\pm0.06$ & $3.52\pm0.04$ \\
 & $\mathrm{ph}$   & 120 & $1$ & $20\pm3$                    & $(3.0\pm0.3)\times10^{2}$    & $(3.5\pm0.3)\times10^{3}$ & $3.16\pm0.06$ & $3.34\pm0.05$ & $3.44\pm0.03$ \\
\bottomrule
\end{tabularx}

\end{adjustwidth}
\end{table}

\vspace{-6pt}

\begin{table}[H]
\caption{Particle
 density $\rho(r)$ [m$^{-2}$] at reference radii $r=100,300,1000$~m and local logarithmic slope $\beta(300)$, evaluated from the fits of Table~\ref{tab:ldf_params}, for~$\theta=15^{\circ}$ and $35^{\circ}$. For~each quantity the three columns correspond to primary energies $E_0=0.07,0.7,7$~PeV. The~muon slopes of the two primaries agree to within the fit uncertainties and show no systematic ordering across energy; a dedicated comparison of the muon lateral shape is provided by the normalized cumulative distribution $\langle N_\mu(<r)\rangle$ (Section~\ref{pattern}).}\label{tab:ldf_density}
\footnotesize
\begin{adjustwidth}{-\extralength}{0cm}
\setlength{\tabcolsep}{3pt}
		\begin{tabularx}{\fulllength}{l L ccc ccc ccc ccc}
\toprule
 & & \multicolumn{3}{c}{\boldmath{$\rho(100)$}} & \multicolumn{3}{c}{\boldmath{$\rho(300)$}} & \multicolumn{3}{c}{\boldmath{$\rho(1000)$}} & \multicolumn{3}{c}{\boldmath{$\beta(300)$}} \\
\cmidrule{3-14}
\textbf{Primary} & \textbf{Species} & \textbf{0.07} & \textbf{0.7} & \textbf{7} & \textbf{0.07} & \textbf{0.7} & \textbf{7} & \textbf{0.07} & \textbf{0.7} & \textbf{7} & \textbf{0.07} & \textbf{0.7} & \textbf{7} \\
\midrule
\multicolumn{14}{c}{\textit{$\theta=15^{\circ}$}}\\
\midrule
\multirow{3}{*}{$\gamma$} & $\mu$ & $2.8\times10^{-4}$ & $3.4\times10^{-3}$ & $3.5\times10^{-2}$ & $5.2\times10^{-5}$ & $5.6\times10^{-4}$ & $5.2\times10^{-3}$ & $1.9\times10^{-6}$ & $1.7\times10^{-5}$ & $1.3\times10^{-4}$ & $2.10$ & $2.23$ & $2.38$ \\
 & $e$ & $0.56$ & $7.6$ & $41$ & $1.4\times10^{-2}$ & $0.15$ & $0.84$ & $7.8\times10^{-5}$ & $5.8\times10^{-4}$ & $3.7\times10^{-3}$ & $3.89$ & $4.15$ & $4.08$ \\
 & $\mathrm{ph}$ & $8.8$ & $84$ & $787$ & $0.25$ & $2.1$ & $17$ & $1.9\times10^{-3}$ & $1.3\times10^{-2}$ & $8.3\times10^{-2}$ & $3.70$ & $3.85$ & $4.01$ \\
\cmidrule(lr){1-14}
\multirow{3}{*}{$p$} & $\mu$ & $5.2\times10^{-3}$ & $4.3\times10^{-2}$ & $0.36$ & $9.9\times10^{-4}$ & $7.6\times10^{-3}$ & $6.0\times10^{-2}$ & $3.9\times10^{-5}$ & $2.6\times10^{-4}$ & $1.9\times10^{-3}$ & $2.07$ & $2.15$ & $2.22$ \\
 & $e$ & $0.27$ & $3.2$ & $36$ & $1.1\times10^{-2}$ & $0.11$ & $1.1$ & $1.2\times10^{-4}$ & $9.8\times10^{-4}$ & $8.3\times10^{-3}$ & $3.37$ & $3.54$ & $3.67$ \\
 & $\mathrm{ph}$ & $4.4$ & $52$ & $543$ & $0.17$ & $1.7$ & $17$ & $1.8\times10^{-3}$ & $1.6\times10^{-2}$ & $0.13$ & $3.41$ & $3.55$ & $3.64$ \\
\midrule
\multicolumn{14}{c}{\textit{$\theta=35^{\circ}$}}\\
\midrule
\multirow{3}{*}{$\gamma$} & $\mu$ & $1.4\times10^{-4}$ & $2.7\times10^{-3}$ & $3.2\times10^{-2}$ & $3.4\times10^{-5}$ & $5.2\times10^{-4}$ & $5.6\times10^{-3}$ & $2.0\times10^{-6}$ & $2.2\times10^{-5}$ & $1.9\times10^{-4}$ & $1.80$ & $2.02$ & $2.17$ \\
 & $e$ & $0.40$ & $5.2$ & $67$ & $1.3\times10^{-2}$ & $0.14$ & $1.5$ & $1.0\times10^{-4}$ & $9.0\times10^{-4}$ & $7.2\times10^{-3}$ & $3.61$ & $3.79$ & $4.00$ \\
 & $\mathrm{ph}$ & $8.4$ & $81$ & $758$ & $0.29$ & $2.6$ & $22$ & $2.8\times10^{-3}$ & $2.2\times10^{-2}$ & $0.16$ & $3.51$ & $3.59$ & $3.71$ \\
\cmidrule(lr){1-14}
\multirow{3}{*}{$p$} & $\mu$ & $4.1\times10^{-3}$ & $3.5\times10^{-2}$ & $0.30$ & $8.8\times10^{-4}$ & $7.1\times10^{-3}$ & $5.8\times10^{-2}$ & $4.5\times10^{-5}$ & $3.1\times10^{-4}$ & $2.4\times10^{-3}$ & $1.91$ & $1.99$ & $2.05$ \\
 & $e$ & $0.21$ & $2.7$ & $33$ & $9.2\times10^{-3}$ & $0.10$ & $1.1$ & $1.3\times10^{-4}$ & $1.2\times10^{-3}$ & $1.1\times10^{-2}$ & $3.23$ & $3.39$ & $3.51$ \\
 & $\mathrm{ph}$ & $3.6$ & $47$ & $524$ & $0.15$ & $1.8$ & $19$ & $2.1\times10^{-3}$ & $2.1\times10^{-2}$ & $0.19$ & $3.26$ & $3.39$ & $3.46$ \\
\bottomrule
\end{tabularx}

\end{adjustwidth}
\end{table}
\unskip

\subsection{\texttt{CORSIKA} Input~Card}\label{Apinputcard}
The card reproduced below is representative of the simulation set described in Section~\ref{simulations}. It corresponds to 100 proton showers with ranged primary energy $E_{0}$ in the interval [$100~\mathrm{TeV}$, $10~\mathrm{PeV}$] and with ranged zenith angle $\theta$ in the interval [$0, 65^{\circ}$]. The~remaining configurations differ only in the primary type (\texttt{PRMPAR}), the~number of showers (\texttt{NSHOW}), the~energy and zenith-angle ranges (\texttt{ERANGE}, \texttt{THETAP}) and the observation level (\texttt{OBSLEV}).

\begin{scriptsize}
\begin{verbatim}
NSHOW   100                                     number of showers to generate
PRMPAR  14                                      prim. particle 1: gamma, 14: proton
ESLOPE  -2.0                                    slope of primary energy spectrum
ERANGE  1E5 1E7                                 energy range in GeV
THETAP  0.  65.                                 range of zenith angle (degree)
PHIP    0.  0.                                  range of azimuth angle (degree)
SEED    KSEED1   0       0                      seed values managed by daemon
SEED    KSEED2   0       0                      seed values managed by daemon
SEED    KSEED3   0       0                      seed values managed by daemon
OBSLEV  4770.E2                                 reference altitude (cm)
ATMOD   22                                      atmospheric model
FIXCHI  0.                                      starting altitude (g/cm**2)
MAGNET  22.388  -8.765                          magnetic field (22.95°S, 67.68°W), 4770m
HADFLG  0  0  0  0  0  2                        flags hadr.interact. & fragmentation
ECUTS   4.326E-1 4.872E-2 2.356E-4 2.356E-4     energy cuts for particles
MUADDI  F                                       additional info for muons
MUMULT  T                                       muon multiple scattering angle
ELMFLG  F   T                                   em. interaction flags (NKG,EGS)
STEPFC  1.0                                     mult. scattering step length fact.
RADNKG  200.E2                                  outer radius for NKG lat.dens.distr.(cm)
LONGI   T   10.   T    F                        longit.distr. & step size & fit & out
\end{verbatim}
\end{scriptsize}

\begin{adjustwidth}{-\extralength}{0cm}

\reftitle{References}

\PublishersNote{}
\end{adjustwidth}
\end{document}